\documentclass[a4paper,fleqn]{cas-sc}

\usepackage[numbers]{natbib}

\usepackage[utf8]{inputenc}
\usepackage[T1]{fontenc}
\usepackage[english]{babel}
\usepackage{amsmath}
\usepackage{amsfonts}
\usepackage{amssymb}
\usepackage{graphicx}

\usepackage{tikz}
\usepackage{subcaption}
\usepackage{amsmath,amssymb,bm}
\usepackage{booktabs}

\tikzset{
  elem/.style={line width=1.1pt,black},
  sublat/.style={densely dashed,gray!70,line width=0.4pt},
  dual/.style={blue!70!black,line width=0.8pt},
  spt/.style={red!80!black}
}

\newcommand{\bxi}{\bm{\xi}}
\newcommand{\bx}{\bm{x}}
\newcommand{\bv}{\bm{v}}
\newcommand{\bn}{\bm{n}}
\newcommand{\bnh}{\hat{\bm{n}}}
\newcommand{\bq}{\bm{q}}
\newcommand{\bF}{\bm{F}}
\newcommand{\tF}{\tilde{\bm{F}}}
\newcommand{\mJ}{\mathbf{J}}
\newcommand{\mS}{\mathbf{S}}

\def\tsc#1{\csdef{#1}{\textsc{\lowercase{#1}}\xspace}}
\tsc{WGM}
\tsc{QE}
\tsc{EP}
\tsc{PMS}
\tsc{BEC}
\tsc{DE}

\begin{document}
\let\WriteBookmarks\relax
\def\floatpagepagefraction{1}
\def\textpagefraction{.001}
\shorttitle{Split-element sampling for FR-DG WMLES}
\shortauthors{Lai Wang}

\title [mode = title]{Split-element sampling for FR-DG WMLES on tetrahedral mesh with application to NASA CRM-HL model}                      
 
\author[1,3]{Lai Wang}[style=chinese]
\cormark[1]
\fnmark[1]
\ead{bx58858@umbc.edu} 

\credit{Conceptualization of this study, Methodology, Software}
\affiliation[1]{addressline={}, 
                city={Gaithersburg},
                postcode={20878}, 
                state={Maryland},
                country={USA}}

\cortext[cor1]{Corresponding author}

\begin{abstract}
We conduct an evaluation of flux reconstruction/discontinuous Galerkin (FR-DG)  wall modeled large eddy simulation (WMLES)  for industrial applications.
We propose to use split-element sampling instead of first layer element sampling to mitigate log layer mismatch on tetrahedral meshes. An element touching the wall is split into 8 child tretrahedra elements such that the mean at the wall-parallel face of the apex child is used for wall model sampling.
This approach maintains a compact sampling for unstructured tetrahedral meshes, which is suitable to multi-GPU computing. 
The proposed method does not need any surface friction calibration, opposed to first layer element sampling demonstrated by channel flow simulations.
Furthermore, we discuss the impact of Vreman subgrid-scale model on separation prediction via studying the periodic hill problem. It was found that separation prediction  of WMLES+SGS modeling is very sensitive to the filter width in outer layer. 
Consistently, when simulating NASA common research model high lift model (CRM-HL) at post stall condition,  the SGS viscosity dictated prediction of inboard separation in free-air simulations. 
We recommend using element filter width for Vreman SGS model to predict separation on coarse grids.
Being able to correctly predict the major physics using around 50--60M degrees of freedom per equation is a good demonstration of the developed DG-FR WMLES framework for industrial applications.
 
\end{abstract}

\begin{highlights}
\item Split-element sampling for WMLES on tetrahedral mesh to mitigate log layer mismatch
\item Vreman SGS viscosity dictates separation prediction on coarse meshes
\item GPU accelerate FR-DG delivers results in time
\end{highlights}


\maketitle

\section{Introduction}
With the advancement in numerical methods and modern accelerators, such as graphics processing unit (GPU), wall resolved larger eddy simulation (WRLES)~\cite{boris1990large} is within our reach for moderate Reynolds numbers $Re\sim10^6$ for simple geometries~\cite{vermeire2017utility}.
For complex geometries at higher Reynolds number, such as the NASA CRM-HL model, the computational cost of WRLES is still massive and it could be considered as a trophy problem for groups with access to prestigious hardware~\cite{witherden2025pyfr,wang2024towards}.
Wall modeled large eddy simulation (WMLES)~\cite{deardorff1970numerical, schumann1975subgrid} models the near wall fluid and resolve outer layer which could substantially save the computational cost. In~\cite{bose2018wall}, the spatial resolution was estimated as $N \propto Re_L^{13/7}$ for WRLES  and   $N \propto Re_L^{1}$ for WMLES. 

Based on classification of WMLES in literature~\cite{bose2018wall, larsson2016large}, WMLES can be categorized as hybrid LES/RANS models and wall-stress models (WSM). We are concerned with WSM in this study, where the outer LES grid extends down to the physical wall, and an auxiliary model computes the wall shear stress to impose as Neumann boundary conditions.
In WMLES, where the wall model samples in the boundary layer has been reported to be critical to avoid log layer mismatch. It is often recommended to sample a few solution points away from the wall~\cite{kawai2012wall}. Later, Yang et al.~\cite{yang2017log} argued spatial/temporal filters are needed to mitigate log layer mismatch. In the context of discontinuous finite element method, such as discontinuous Galerkin method~\cite{cockburn1989tvb, cockburn2001runge}, flux recosntruction method~\cite{huynh2007flux,vincent2011new, wang2009unifying}, it was suggested to sample the second layer element~\cite{frere2017application}.
However, the second layer element only makes sense within a surface-normal-structured mesh, such as prism inflation layer or hexhedral inflation layer. For purely unstructured tetrahedral mesh, sampling away from the wall in the wall normal direction means searching and bookkeeping of the sampling points. This could be inefficient for distributed GPU computing. To overcome this problem, Wang in his recent work~\cite{wang2022high-wmles} proposed to directly sample from the first layer element by taking the volume mean as the sample data piont, which functions as a spatial filter and he boosted the surface friction computed from the wall model due to skin friction under-prediction. The under-prediction is mostly caused by severe under-resolution in first layer mesh such that a log layer mismatch is deemed to happen. In our numerical experiments, we will demonstrate this calibration procedure does not generalize as it is very sensitive to mesh distribution, SGS modeling, and a calibrated value for attached flow does not directly transfer to separated flow.

To overcome this issue, a natural solution is to find a sampling point away from the wall while compactness is maintained. 
We propose a split-element sampling approach for tetrahedral meshes to mitigate log layer mismatch. Specifically, we split a wall tetrahedral element into 8 child tetrahedra following  the work by Burstedde and Holke~\cite{burstedde2016tetrahedral} such that the apex child can be used for sampling. All child tetrahedra touching the wall sample at the wall-parallel face of the apex child via taking the mean value of the face. Currently, the split is done on CPU and the updated mesh will be posted to GPU. 
The split-element sampling alleviates log layer mismatch and no Wang style surface friction boost is needed.

We are concerned with a equilibrium model~\cite{allmaras2012modifications} coupled with Vreman subgrid-scale model~\cite{vreman2004eddy}. Several studies have shown that an equilibrium wall model, when paired with sufficient outer-layer grid resolution (particularly in the shear layer) and an appropriate SGS model, can capture separation onset and bubble dimensions surprisingly well, whereas non-equilibrium wall models primarily yield clearer gains in near-wall skin friction within separated and recovery zones or on coarser meshes~\cite{park2017wall,iyer2016comparative,cho2021wall}.
We discuss the impact of Vreman SGS model on separation prediction through thorough numerical experiments on both periodic hill flow and CRM-HL at post stall condition. Our recommendation is that element filter width should be used for under-resolved WMLES with coarse grids. We acknowledge the calibration work done by Duan and Wang~\cite{duan2024calibrating}. However, their recommendation was based on attached flows.

The remainder of this paper is organized as follows. In Section~\ref{sec:bg}, we briefly go over the background of numerical methods used in this study. In Section~\ref{sec:WMLES}, we discuss the proposed split-element sampling approach for WMLES with Vreman SGS model.
In Section~\ref{sec:verify}, the developed method is verified on canonical turbulence benchmarks. Section~\ref{sec:crm-hl} documents our finding of the impact of SGS model on separation prediction and the prediction results with the split-element sampling approach. We conclude this work in Section~\ref{sec:conclusion}.

\section{Background}\label{sec:bg}
\subsection{Governing equations}\label{subsec:governing_equations}
The compressible Navier--Stokes equations in conserved variables
$u=(\rho,\rho\bv,E)\in\mathbb{R}^{d+2}$ on a computational domain $\Omega(t)$ read
\begin{equation}
  \frac{\partial u}{\partial t} + \nabla\cdot \bF=0,
  \qquad E=\frac{p}{\gamma-1}+\tfrac12\rho|\bv|^2,
\end{equation}
where $\bF=\left(\bF^{I}(u)-\bF^{V}(u,\nabla u)\right)$. Herein, $\bF^{I}$ is the inviscid Euler flux and $\bF^{V}$ is the Newtonian viscous flux where constant $\mu$ and Prandtl number $\mathrm{Pr}$ are assumed. 

The computational domain $\Omega_h$ is tessellated into non-overlapping elements $\{\Omega_e\}$ and each element $\Omega_e$ is mapped onto a reference element $\hat\Omega$ under a polynomial map of degree $q$,
\begin{equation}
  \bx(\bxi,t)=\sum_a N_a(\bxi)\,\bx_a(t).
\end{equation}
We consider quadratic elements in this work, namely, $q=2$. Our code was developed to support rigid grid motion. The grid velocity $\bv_g=\partial\bx/\partial t|_{\bxi}$ is evaluated
at every solution point by differentiating the analytical rigid motion. For this mapping, the Jacobian matrix and its determinant are
\begin{equation}
  \mJ_{di}=\frac{\partial x_d}{\partial \xi_i},\qquad J=\det\mJ .
\end{equation}

We solve the governing equation in the reference coordinate system and the arbitrary Lagrangian--Eulerian form is
\begin{equation}\label{eq:transformed}
  \frac{\partial (J u)}{\partial t} + \nabla_{\xi}\cdot \tF = 0,\qquad
  \tF_i = \sum_{d} S_{id}\left(F_d(u,\nabla u) - u\,v_{g,d}\right),
\end{equation}
with the physical gradient $\nabla_x u = J^{-1}\mS^{\mathsf T}\nabla_{\xi} u$ and $S_{id} = J\,(\mathbf{J}^{-1})_{id}$. Expanding the time
derivative gives the form that is integrated,
\begin{equation}
  \frac{\partial u}{\partial t} = -\frac{1}{J}\left[\nabla_{\xi}\cdot\tF + u\,\frac{\partial J}{\partial t}\right].
  \label{eq:ale}
\end{equation}
Since we only consider rigid motion, $\frac{\partial J}{\partial t} = 0$, we practically only solve 
\begin{equation}\label{eq:ale_final}
  \frac{\partial u}{\partial t} = -\frac{1}{J}\nabla_{\xi}\cdot\tF .
\end{equation}

\subsection{Spatial discretisation}\label{subsec:fr_discretizations}
The flux reconstruction method has unified a wide range of discontinuous finite element method~\cite{huynh2007flux,vincent2011new, wang2009unifying}. In general,
in each element, the solution is the nodal interpolant through $N_p$ solution points,
\begin{equation}
u_h(\bxi)=\sum_j u_j\,\ell_j(\bxi)
\end{equation}
where $u_j$ is the solution at point $j$ and $\ell_j(\bxi)$ is the corresponding Lagrange polynomial. And the flux follows the similar approach
\begin{equation}
\tilde F_h(\bxi)=\sum_j \tilde F_j\,\ell_j(\bxi)
\end{equation}
where $F_j$ is the solution at point $j$ and $\ell_j(\bxi)$ is the corresponding Lagrange polynomial. For nonlinear problems, such approach will often introduce aliasing errors especially when the physics is under-resolved. Over-integration can be used for dealiasing~\cite{Gassner2013}. We use the quadrature points from PyFR~\cite{witherden2025pyfr} for simplex elements to do volume integration exact up to $3p$ for inviscid part. No over integration is done for viscous terms albeit the metric-related terms in~\eqref{eq:transformed} will make the viscous term nonlinear.
The implemented solver supported $\mathbb{P}^2$ to $\mathbb{P}^4$. In our numerical experiments, we will only consider $\mathbb{P}^2$.

At every solution point $\tF_i$ is formed from $u_j$, $\nabla u_j$ and the local metric, and its
interpolant is differentiated,
\begin{equation}
  \left(\nabla_\xi\cdot\tF\right)^{\mathrm{vol}}_j = \sum_i\sum_l D^{(i)}_{jl}\,\tF_{i,l},
\end{equation}
where $D$ is referred to as the local differentiation matrix. In FR, the divergence is reconstructed as
\begin{equation}\label{eq:lift}
  \left(\nabla_\xi\cdot\tF\right)_j = \left(\nabla_\xi\cdot\tF\right)^{\mathrm{vol}}_j
  + \sum_f\sum_{q\in f} C_{j,fq}\;\left[\bF^*-\bF(u_f)\right]_{fq}\!\cdot\bn_{fq}.
\end{equation}
Here, $\bF^*\!\cdot\bn$ is the common flux and 
$[\bF^*-\bF(u_f)]\cdot\bn$ is called the interface jump term, where $\bF$ includes the grid-velocity term $-u\,(\bv_g\cdot\bn)$. At a flux point of face $f$ with reference outward normal $\bnh_f$, the physical unit normal and the
area scale are
\begin{equation}
  \bn = \frac{\mS^{\mathsf T}\bnh}{|\mS^{\mathsf T}\bnh|},\qquad a_f=|\mS^{\mathsf T}\bnh|.
\end{equation}
In the context of FR, the second term on the right hand side of the above equation~\eqref{eq:lift} is called the correction term while in DG, it is often called the lift term.
In our implementation, we recover the strong form nodal DG formulation with the correction matrix $C=M^{-1}M_f$~\cite{hesthaven2008nodal}. 
The common flux consists of inviscid and viscous parts. For the inviscid part, a Rusanov flux with the grid velocity,
\begin{equation}
  \bF^{I*}\!\cdot\bn = \tfrac12\left[\bF^{I}(u_L)+\bF^{I}(u_R)\right]\cdot\bn - \tfrac12\lambda\,(u_R-u_L),
\end{equation}
is used, where   $\lambda=\max_{s=L,R}\left(|v_{n,s}-v_{g,n}|+c_s\right)$.
The local discontinuous Garlerkin (LDG) method~\cite{cockburn1998local} is used for viscous common flux computations. To start with, the gradient is lifted in reference space and mapped to physical space,
\begin{align}
\left(\nabla_\xi u\right)_j &= \sum_l D_{jl}\,u_l + \sum_f\sum_{q\in f} C_{j,fq}\,\bnh_f\left[\hat u-u_f\right]_{fq},\\
\bq_j &= \frac{1}{J_j}\,\mS_j^{\mathsf T}\left(\nabla_\xi u\right)_j,
\end{align}
with the one-sided common state $\hat u = (\tfrac12-\beta)\,u_L + (\tfrac12+\beta)\,u_R$. The
viscous common flux evaluates each side from its own state and gradient,
\begin{align}
  \bF^{V*}\!\cdot\bn = (\tfrac12+\beta)\,\bF^{V}(u_L,\bq_L)\cdot\bn + (\tfrac12-\beta)\,\bF^{V}(u_R,\bq_R)\cdot\bn - \tau\,\left[u_R-u_L\right]_{k\ge1},
\end{align}
with $\beta\in[-\frac{1}{2},\frac{1}{2}]$ and $\tau\ge 0$. In practice, we only choose single-sided $\beta$ for a compact stencil to reduce MPI communications. The penalty acts only on
momentum and energy ($k\ge1$) as the continuity equation carries no viscous flux.   The
total common flux is $\bF^*=\bF^{I*}-\bF^{V*}$. In all our simulations reported in this work, $\tau = 0$.

\subsection{Implicit time integration}
     
In this study, the explicit first stage, singly diagonally implicit Runge--Kutta (ESDIRK) methods  are considered.
The ESDIRK method from time step $ n $ to $ n+1 $ reads 
\begin{equation}\label{ESDIRK2}
\begin{cases}
u^{n+1} = u^{n}+\Delta t\,
\sum_{i=1}^{s}b_i\,R(u_i),\\
{u}_1 = {u}^n,\\
{u}_i = \Delta t \, a_{ii}\, {R}({u}_i)+{u}^n+\Delta t\, \sum_{j=1}^{i-1}a_{ij}{R}({u}_j),		
\end{cases}
\end{equation}
where $i=2,\dots,s$ and $s$ is the number of stages. ESDIRK2~\cite{kennedy2016diagonally}  was used for all simulations in this work and a thorough study of a series of ESDIRK methods coupled with FR-DG can be found in our previous work~\cite{wang2020comparison}.
One needs to solve the nonlinear equations in Eq.~\eqref{ESDIRK2}.
A preconditioner based on our discoveries in previous work~\cite{wang2022nonlinear} was developed for Jacobian-free Newton-Krylov method~\cite{knoll2004jacobian} which allowed us to run WMLES simulations at massive CFL numbers with low memory footprint. 
All numerical experiments were carried out on a retired data-center server with 2 Intel Xeon E5-2697 v4 (Broadwell) CPUs and 8 NVIDIA Tesla P100-PCIE-16GB GPUs.
Due to the limitation of available hardware, we used single precision calculations such that the large simulation could fit in the hardware and the reduction of memory traffic directly brought a $2\times$ speedup as the developed code is mostly memory bounded.
We will leave the discussions to future work.
\section{Wall modeled LES}\label{sec:WMLES}
\subsection{Split-element sampling}
Wall modeled large eddy simulation (WMLES) assumes fully developed turbulent flow such that the near wall layer follow the turbulence wall law and subsequently, the near wall solution can be modeled while the outer layer are to be resolved with a significant reduction in computational cost. We consider the modified  Spalart–Allmaras (SA)
turbulence model~\cite{allmaras2012modifications} for the wall law,  which reads
\begin{equation}\label{wall_law}
u^+ = a_0 + a_1 \log\big((b_1 + y^+)y^+ + c_1\big) + a_2 \log\big((b_2 + y^+)y^+ + c_2\big) + a_3 \tan^{-1}(b_3 y^+ + c_3) + a_4 \tan^{-1}(b_4 y^+ + c_4)
\end{equation}
with
\begin{align*}
a_0 &= -6.33792, & a_1 &= -1.33017, & a_2 &= 2.54968, &a_3 &= -3.63975, & a_4 &= 3.59946, \\
b_1 &= -13.8574, & b_2 &= 16.2964,  & b_3 &= -0.133902, &b_4 &= 0.134047, \\
c_1 &= 103.78,   & c_2 &= 122.046,  & c_3 &= 0.927768, &c_4 &= 1.09224.
\end{align*}

At each step, we solve the following nonlinear equation for $u_\tau$
\begin{equation}
U_s=u_\tau\cdot\,f(y_s\,u_\tau/\nu),\quad y^+ = y_s\,u_\tau/\nu 
\end{equation}
where $U_s$ is the tangential velocity to the wall at the sampling point and $y_s$ is the distance of wall flux point to the sampling point
and $\nu$ is the dynamic viscosity. $f(y^+)$ is the wall law defined as Eq.~\eqref{wall_law}. Then the surface friction can be computed through
\begin{equation}
    u_\tau = \sqrt{\frac{\tau_w}{\rho_w}}
\end{equation}
The surface friction will be supplied at wall boundary after removing the component which is in the same direction as the near wall velocity such that it strictly dissipates energy from the fluid. The near wall velocity is interpolated from interior solution at the boundary with a slip wall boundary condition~\cite{wang2022high-wmles}. 
In WMLES with coarse grids, turbulence is under-resolved and it is more severe in the first layer of elements.
We use Vreman subgrid-scale (SGS) model~\cite{vreman2004eddy} to model the under-resolved part, which stabilizes the simulation in addition to the volume over-integration.  
The Vreman SGS model reads
 \begin{align}
  \alpha_{ij} &= \frac{\partial  u_j}{\partial x_i}, \qquad
  \alpha_{ij}\alpha_{ij} = \sum_{i,j}\alpha_{ij}^2 , \\[4pt]
  \beta_{ij} &= \Delta^2\, \alpha_{mi}\,\alpha_{mj}, \\[4pt]
  B_\beta &= \beta_{11}\beta_{22}-\beta_{12}^2
            +\beta_{11}\beta_{33}-\beta_{13}^2
            +\beta_{22}\beta_{33}-\beta_{23}^2 , \\[4pt]
  \nu_t &= c_v \sqrt{\frac{B_\beta}{\alpha_{ij}\alpha_{ij}}},
  \qquad \mu_t = \rho\,\nu_t ,\label{eq:sgs_nut}
  \end{align}
Here $c_v=0.07$ and at every solution point $\boldsymbol\xi_i$ of an element
  of degree $p$, the filter width is
  \begin{equation}
    \Delta_i = \frac{1}{\gamma}\,
    \bigl(V_{\mathrm{ref}}\,\lvert\det J(\boldsymbol\xi_i)\rvert\bigr)^{1/3},
    \qquad
    \gamma =
    \begin{cases}
      1, & \text{element width},\\[2pt]
      p+1, & \text{subcell width}.
    \end{cases}
    \label{eq:delta}
  \end{equation}
Vreman was designed that $\nu_t$ vanishes in laminar shear and in the viscous sublayer. We use an isotropic formulation for the filter width since an isotropic mesh is encouraged for WMLES~\cite{wang2022high-wmles}.
In~\cite{wang2022high-wmles}, no details were given regrading the SGS filter. But in a later publication from the group~\cite{duan2024calibrating}, a detailed study of different SGS methods were studied and Vreman was found to be the best.
The major implementation difference from our work is that the filter width was defined as a constant at all solution points as 
\begin{equation}
\Delta = \frac{V^{1/3}}{\sqrt{p+1}}.
\end{equation}
The scaling of $\sqrt{p+1}$ was found to yield the best results with their cell-wise constant filter width for channel flow without separation. Also the SGS dissipation $\nu_t$ was defined as volume mean.

In literature, it is reported that sampling the first layer of wall elements will lead to log layer mismatch. And it was suggested in~\cite{kawai2012wall} that sampling should be a few points away from the wall. For discontinuous Galerkin method, Fr{\`e}re et al.~\cite{frere2017application} suggested to sample at the interface between the first and second layer where the sampled data come from the second layer elements. However, in a tetrahedral mesh, there is no clear definition of first and second layer of elements off the wall. Therefore, first layer element sampling is still attractive for its compactness instead of bookkeeping sampling points in the normal direction away from the wall. Wang proposed a fix which is to correct the wall model while sampling in element mean as~\cite{wang2022high-wmles}
\begin{equation}
    \tau_w = \sigma \tau_{w,\mathrm{old}}
\end{equation}
to correct the under-predicted wall shear so the compactness can be maintained.

\begin{figure}
\centering
\includegraphics[width=0.5\linewidth]{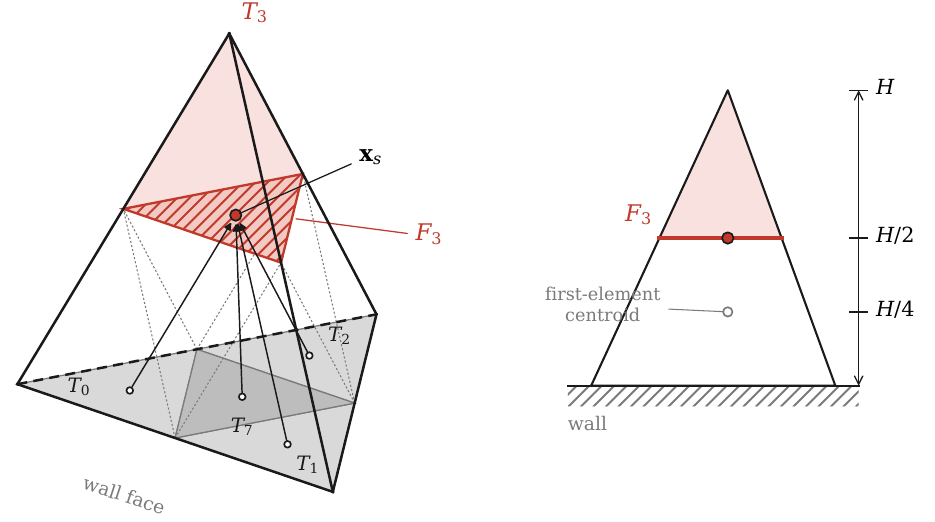}
\caption{Diagram of the split-element sampling.}
\label{fig:schematiccornerfacesample}
\end{figure}

In this work, we split the wall tetrahedral elements into 8 child tetrahedra such that we can sample at the face of the apex child which is parallel to the wall. 
A schematic view of the approach can be found in Figure~\ref{fig:schematiccornerfacesample}.    Let $\{\boldsymbol\xi_k\}_{k=1}^{N_f}$ be the flux points on the bottom face of the apex child, which is $T_3$ in Figure~\ref{fig:schematiccornerfacesample} and
  $\ell_k$ their Lagrange basis on the reference triangle. With a face
  quadrature rule $\{\boldsymbol\xi_q,\omega_q\}$,
  \begin{equation}
    \hat w_k = \sum_q \omega_q\,\ell_k(\boldsymbol\xi_q), \qquad \hat w_k \ge 0 .
  \end{equation}
  For a curved face, the weights are Jacobian-weighted as
  \begin{equation}
    \tilde w_k = \frac{\hat w_k J_k}{\sum_{m=1}^{N_f} \hat w_m J_m}.
  \end{equation}
The sample state is the average of states at flux points following
  \begin{equation}
    \bar{\mathbf u} = \sum_{i=1}^{N_s} m_i\,\mathbf u_i^{T_3},
    \qquad
    m_i = \sum_{k=1}^{N_f} \tilde w_k L_{ki},
  \end{equation}
where $L_{ki}$ is the interpolation operator from interior to the flux points.
  At each wall flux point $p$ on the wall elements $\mathbf x_{w,p}$ and unit normal
  $\mathbf n_p$,
  \begin{align}
    \bar{\mathbf u} &= \overline{\rho\mathbf u}\,/\,\bar\rho, \\
    U_{\parallel,p} &= \bigl\lVert \bar{\mathbf u} - (\bar{\mathbf u}\cdot\mathbf n_p)\,\mathbf n_p \bigr\rVert, \\
    \Delta y_p &= (\mathbf x_{w,p} - \mathbf x_s)\cdot\mathbf n_p ,
  \end{align}
  and the equilibrium wall model returns
  $\tau_{w,p} = \tau_{\mathrm{wm}}(U_{\parallel,p},\Delta y_p,\bar\rho,\mu)$.

In a tetrahedral mesh, elements that only have a corner or edge touching the wall will not be sampled. But they are first layer boundary elements and its impact will cascade to neighboring elements through surface correction/lift. We will discuss how splitting of these node-touching elements in our following experiments.
Splitting will lead to nonconforming interfaces and we use Kopriva's work in~\cite{KOPRIVA1996475} to ensure conservation. The derivation for DG-FR is the same as our work~\cite{wang2024efficienttree}, except the presence of curved faces. 

\begin{figure}
\centering
\includegraphics[width=0.8\linewidth]{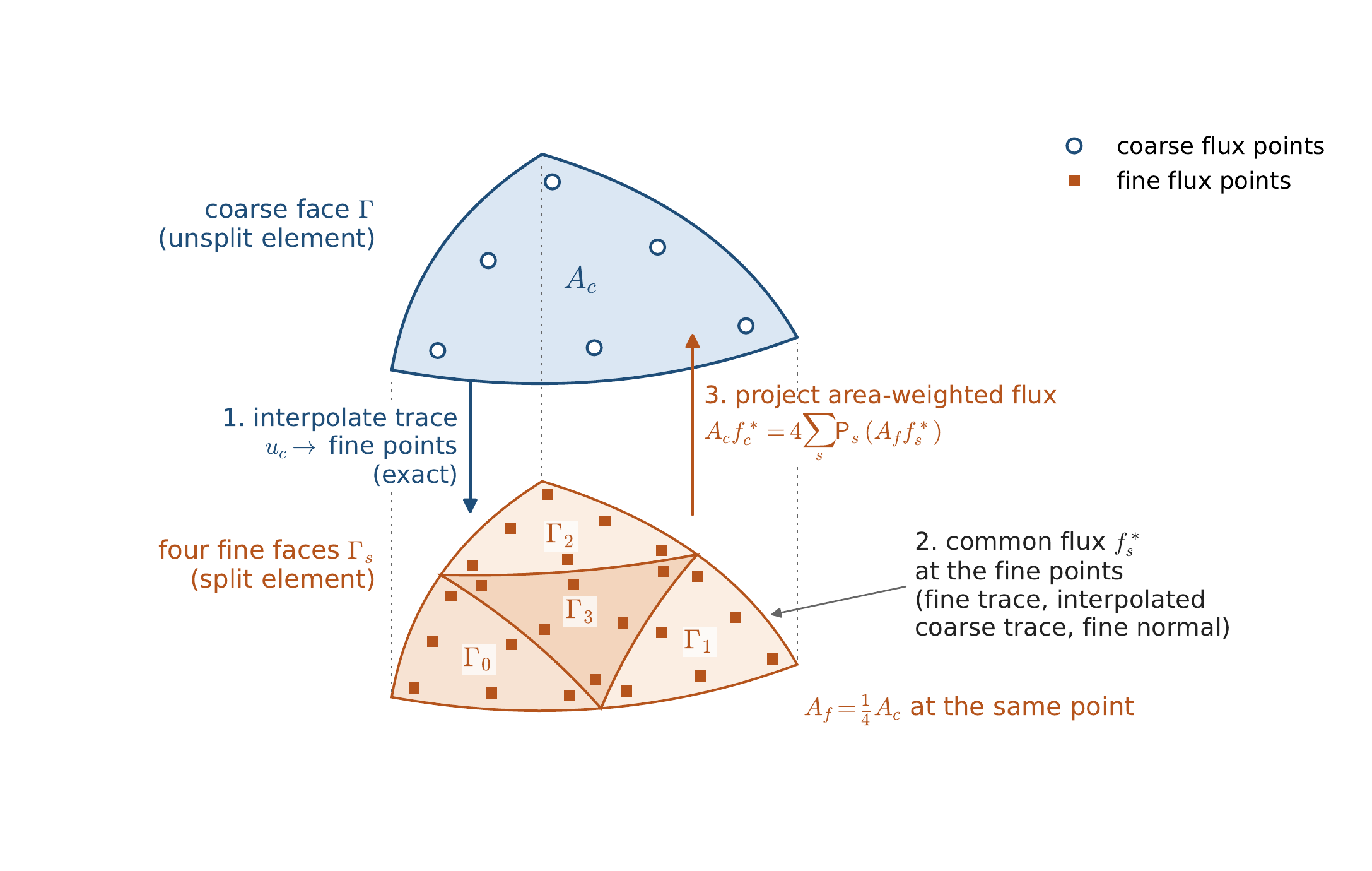}
\caption{Diagram of curved mortar face.}
\label{fig:mortarfacediagram}
\end{figure}

Figure~\ref{fig:mortarfacediagram} illustrates how we handle conservation through a curved mortar face.
A coarse face $\Gamma$ meets four fine faces $\Gamma_s$, $s=0,\dots,3$, which tile it exactly because each child
element is the restriction of its parent's geometric map. Let $A=|J\,\mathsf{S}^{T}\hat{\bm n}|$ denote the
face area factor (physical area per unit reference area), so that at the same physical point
\begin{equation}
A_c = 4\,A_f .
\end{equation}
The common flux $f^{*}_s$ is computed once, at the fine flux points, from the fine trace and the coarse trace
interpolated to those points. The fine elements use $f^{*}_s$ directly. The coarse element receives the
$L^2$ projection $\Pi$ onto its face polynomial space of the {area-weighted} flux,
\begin{equation}
{\;A_c\,f^{*}_c \;=\; \Pi\bigl(A_c\,f^{*}\bigr)
\;=\; 4\sum_{s=0}^{3}\mathsf{P}_s\bigl(A_f\,f^{*}_s\bigr)\;},
\qquad
\mathsf{P}_s=\mathsf{M}^{-1}\!\int_{\Gamma_s}\!\bm{\ell}\,\bm{\ell}_s^{T}\,d\hat{S},
\label{eq:mortar-short}
\end{equation}
where $\bm\ell$ and $\bm\ell_s$ are the coarse and fine face bases and $\mathsf{M}$ is the coarse face mass
matrix. The quantity projected is $A f^{*}$, the flux per unit
{reference} area, which is what the flux-reconstruction correction lifts.
 
The splitting method follows~\cite{burstedde2016tetrahedral}, which is very similar approach to our previous work on linear octree~\cite{wang2024efficienttree}. We were able to reuse many of the developed method to implement it on CPU and 2:1 balance was only done on host and copied to GPU and no dynamic adaptation was supported. Porting it to multi-GPU system will beyond the scope of this work.

\section{Verification of WMLES}\label{sec:verify}
\subsection{Mass flow controller}
We studied channel flow~\cite{kim1987turbulence,lee2015direct} and periodic hill flow~\cite{Breuer2009, rapp2011flow} to verify the developed method. A controller on mass flow~\cite{quadrio2016does} is developed to reach converged solution faster than a constant driving force.
Both cases are periodic in the streamwise direction $x$, with period $L_x$ and fluid
  volume $V$. They are driven by a body force $f(t)$ that is uniform in space and varies                                                                                                               
  only in time. It enters the momentum and energy equations as
  \begin{equation}
    \frac{\partial (\rho \mathbf{u})}{\partial t} + \nabla\cdot\mathbf{F}_{\rho\mathbf{u}}
      = f(t)\,\mathbf{e}_x ,
    \qquad
    \frac{\partial (\rho E)}{\partial t} + \nabla\cdot\mathbf{F}_{\rho E}
      = f(t)\, u .
    \label{eq:mf_source}
  \end{equation}
  Here $f$ carries the mean streamwise pressure drop over one period, which periodic boundary
  conditions cannot impose through the pressure field. The local pressure distribution develops
  freely on top of it. The walls are isothermal, so the work $f(t)\, u$ leaves the domain as
  wall heat flux.
  The section-averaged mass flow rate is evaluated as a volume integral,
  \begin{equation}
    \dot m(t) = \frac{1}{L_x}\int_{V} \rho u \,\mathrm{d}V ,
    \qquad
    \bar A = \frac{V}{L_x},
    \label{eq:mf_measure}
  \end{equation}
  where $\bar A$ is the mean cross-section area. In a periodic domain every section $x =$ const
  carries the same mean mass flux, so $\dot m$ needs no particular section. The target is set
  at a reference section of area $A_\mathrm{ref}$ where the bulk velocity $U_b$ is defined:
  \begin{equation}
    \dot m^{*} = \rho_\mathrm{ref}\, U_b\, A_\mathrm{ref} .
    \label{eq:mf_target}
  \end{equation}
  For the channel every section is identical, so $A_\mathrm{ref} = \bar A = 2\delta L_z$. For
  the periodic hill the bulk velocity is defined at the crest so $A_\mathrm{ref} = (L_y - h)L_z$. There
  $A_\mathrm{ref} < \bar A$, because the cross-section varies along the hill.

The mass flow error can be formulated as
  \begin{equation}
    e(t) = \frac{\dot m^{*} - \dot m(t)}{\bar A},
    \label{eq:mf_error}
  \end{equation}
  and a standard controller for the force $f(t)$ reads
  \begin{equation}
    f(t) = K_p\,e(t) + K_i\int_{t_0}^{t} e(t')\,\mathrm{d}t' + f_0 ,
    \label{eq:mf_pi}
  \end{equation}
  where $f_0$ is the initial value of the integral term.
  Integrating the momentum equation in \eqref{eq:mf_source} over $V$, the fluxes through the
  periodic faces cancel, which leaves
  \begin{equation}
    \frac{\mathrm{d}\dot m}{\mathrm{d}t} = \bar A\, f(t) - \frac{D(t)}{L_x},
    \qquad
    D = \oint_{\partial V_w} \left( p\, n_x - \tau_{xj}\, n_j \right) \mathrm{d}S ,
    \label{eq:mf_balance}
  \end{equation}
  where $\partial V_w$ is the union of all walls, $\mathbf{n}$ is the unit normal pointing out
  of the fluid, and $\tau_{ij}$ is the viscous stress. $D$ is the total streamwise
  wall drag: the pressure drag $D_p$ plus the friction drag $D_f$. 
Differentiate the error~\eqref{eq:mf_error} in time gives
$$\frac{\mathrm{d}e}{\mathrm{d}t} = -\frac{1}{\bar A}\frac{\mathrm{d}\dot m}{\mathrm{d}t} = -f(t) + \frac{D(t)}{V} $$
Further differentiation in time once yields
$$\frac{\mathrm{d}^2 e}{\mathrm{d}t^2} + K_p\frac{\mathrm{d}e}{\mathrm{d}t} + K_ie = \frac{1}{V}\frac{\mathrm{d}D}{\mathrm{d}t}.$$
For slowly varying $D$, we can drop the last term and set $K_p$ and $K_i$ to get the following
  \begin{equation}
    \frac{\mathrm{d}^2 e}{\mathrm{d}t^2} + \frac{2}{\tau}\frac{\mathrm{d}e}{\mathrm{d}t}
      + \frac{1}{\tau^{2}}\,e = 0 ,
    \label{eq:mf_loop}
  \end{equation}
  which is a critically damped response with a double pole at $s = -1/\tau$.
  At each accepted time step $t^{n}$, with step size $\Delta t^{n}$, the solver evaluates
  \begin{align}
    e^{n} &= \frac{\dot m^{*} - \dot m(\mathbf{U}^{n})}{\bar A}, \\
    I^{n} &= I^{n-1} + \left(t^{n} - t^{n-1}\right)\frac{e^{n}}{\tau_e^{2}},
    \qquad I^{0} = f_0, \\
    f^{n} &= I^{n} + \frac{2}{\tau_e}\,e^{n},
    \qquad \tau_e = \max\!\left(\tau,\, 2\Delta t^{n}\right),
    \label{eq:mf_discrete}
  \end{align}
  and holds $f^{n}$ fixed over $[t^{n}, t^{n+1}]$, including all implicit stages and Newton
  iterations, so the forcing does not enter the Jacobian. $I^{n}$ and $t^{n}$ are written with
  each restart state and restored on restart.
  In statistically steady state, \eqref{eq:mf_balance} gives
  \begin{equation}
    \langle f \rangle\, V = \langle D \rangle = \langle D_p \rangle + \langle D_f \rangle .
    \label{eq:mf_mean}
  \end{equation}
  For the channel the walls are flat ($n_x = 0$), so $D_p = 0$, and both walls have area
  $L_x L_z$. With $V = 2\delta L_x L_z$ this gives
  \begin{equation}
    \langle \tau_w \rangle = \langle f \rangle\, \delta ,
    \qquad
    \frac{\langle \tau_w \rangle}{\tau_{w,\mathrm{ref}}}
      = \frac{\langle f \rangle\,\delta}{\rho\,u_{\tau,\mathrm{ref}}^{2}} .
    \label{eq:mf_tauw}
  \end{equation}
  At constant mass flow, an error in the modelled wall stress therefore appears directly in
  $\langle f\rangle$, whereas a prescribed constant force would show it as a change in bulk
  velocity. For the periodic hill, $\langle f\rangle$ balances the hill's pressure drag plus
  the friction on both walls, so it measures the total drag and cannot be split into wall
  stress alone. There the wall shear is evaluated directly from the wall model.

\subsection{Channel flow}
\begin{figure}
\centering
\includegraphics[width=0.9\linewidth]{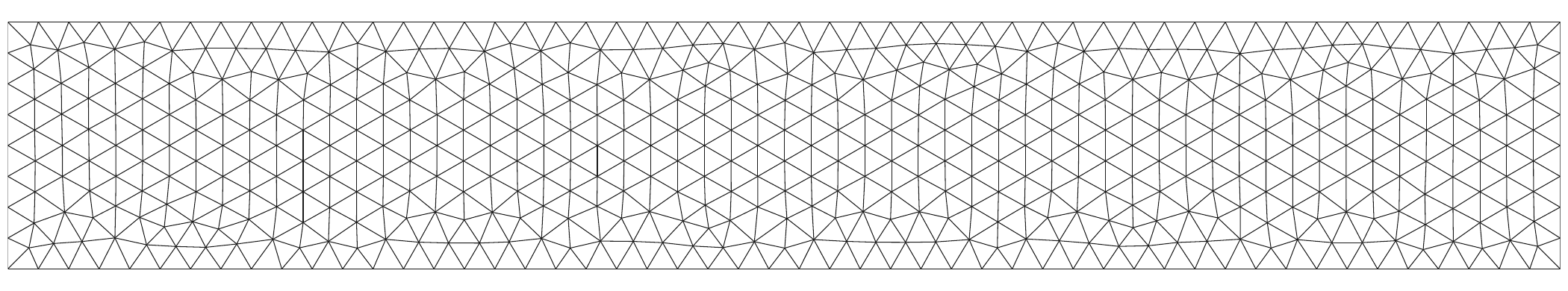}
\caption{Front view of isotropic mesh for channel flow}
\label{fig:fig19channelcoarsemeshfront}
\end{figure}

\begin{figure}
\centering
\includegraphics[width=0.9\linewidth]{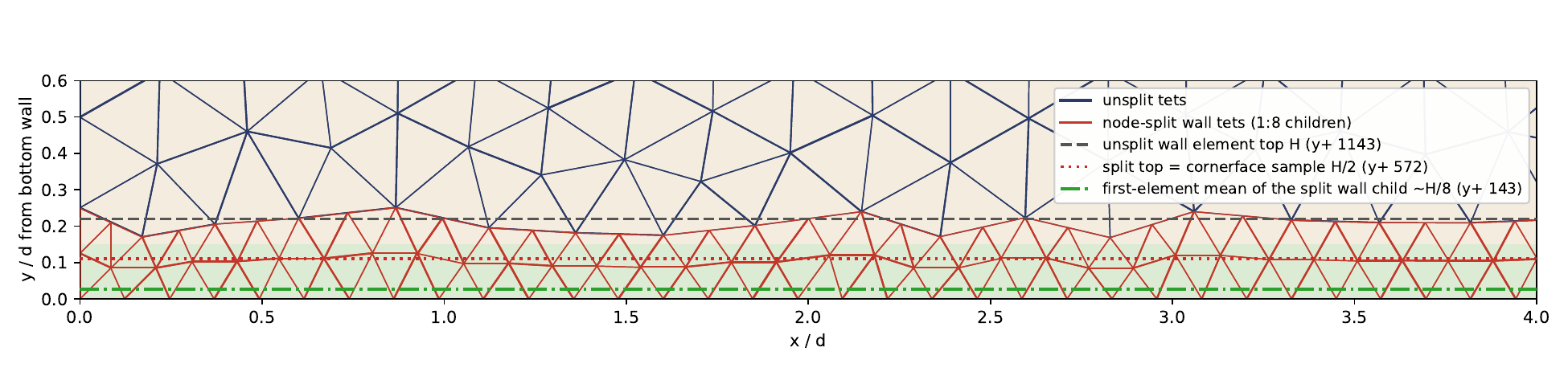}
\caption{Front view of node-touching split in the left-bottom corner of the domain.}
\label{fig:fig0dcoarsenodesplitfront}
\end{figure}
We start our discussions by reproducing Wang style calibration on the channel flow at Reynolds number 5\,200~\cite{wang2022high-wmles,lee2015direct}.
The computational domain is defined in $[0,4\pi]\times[-1,1]\times[0,4\pi/3]$, normalized by half height of the channel $\delta$.
An isotropic mesh was generated with a nominal height of $0.25\delta$ as shown in Figure~\ref{fig:fig19channelcoarsemeshfront}. The mesh before any splitting had 30\,566 elements. 
Splitting the face-touching elements resulted in 59\,014 elements and splitting node-touching elements led to 104\,066 elements.
A fine mesh was generated with nominal height of $0.125\delta$ which had 220\,405 elements. Splitting resulted in 330\,725 and 501\,007 for face-touching and node-touching elements, respectively.

Element filter width was used for elements having a face touching the wall in these meshes and different Vreman filter width in outer elements were tested. The choice of element filter width for wall-face elements was based on the observation that a subcell filter width for these elements often led to failure when we simulated post-stall of CRM-HL model.
Note that we use the nominal SGS $\nu_t$ from a subell filter with as a reference. So $9\times$ nominal SGS eddy viscosity means $\sqrt{9}\times$ filter width based on equations~\eqref{eq:sgs_nut}. We will follow this convention throughout the discussion in the rest of the paper.

\begin{figure}
\centering
\includegraphics[width=0.9\linewidth]{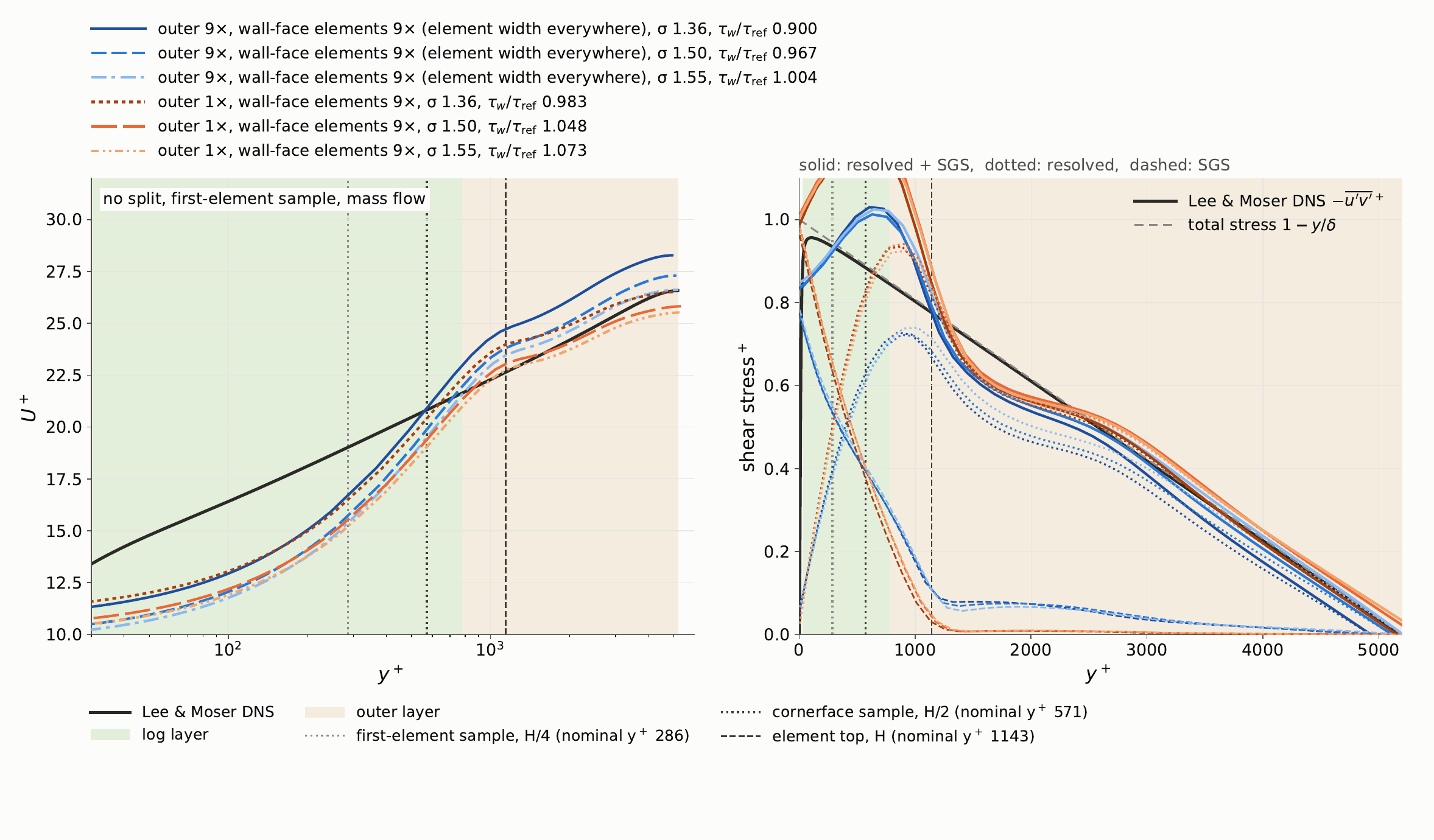}
\caption{Wang style calibration of first layer element sampling for channel flow at Re 5\,200. $9\times$ means $9\times$ the nominal SGS $\nu_t$ with subcell filter width.}
\label{fig:fig5mzjtypefirstelementvsfilterwidthmassflow}
\end{figure}

The overall results can be found in Fig~\ref{fig:fig5mzjtypefirstelementvsfilterwidthmassflow}. When subcell filter width was applied to outer elements excluding wall-face elements, 
our calibrated $\sigma$ was in the range of 1.36-1.55 for $\mathbb{P}^2$,  which agreed with Wang's work.
The $\sigma$ calibration basically shifts the $U^+$ curve lower to match the DNS results. The best $\sigma$ is up to where the targeted matching location is. Larger $\sigma$ shifts the curve lower such that the matched region shifting towards the log layer from outer layer. The $\sigma$ calibration functions as an amplifier of the computed shear from a mismatched sampling location to sink energy in the bulk. Different choice of $\sigma$ will have different level of under-prediction of the wall shear stress.
In Figure~\ref{fig:fig5mzjtypefirstelementvsfilterwidthmassflow}, we documented the predicted $\tau_{w}/\tau_{ref}$ from different $\sigma$. When element filter width was used in the entire domain, a larger $\sigma$ was needed to match the reference wall friction while a smaller one was sufficient when outer elements is filtered with subcell width. Noticeably, the modeled Reynolds shear stress in the first layer of elements are significantly larger than outer layer regardless it is subcell width or element width in outer elements. This explains the robustness issues as the first layer of elements are highly under-resolved.  

\begin{figure}
\centering
\includegraphics[width=0.9\linewidth]{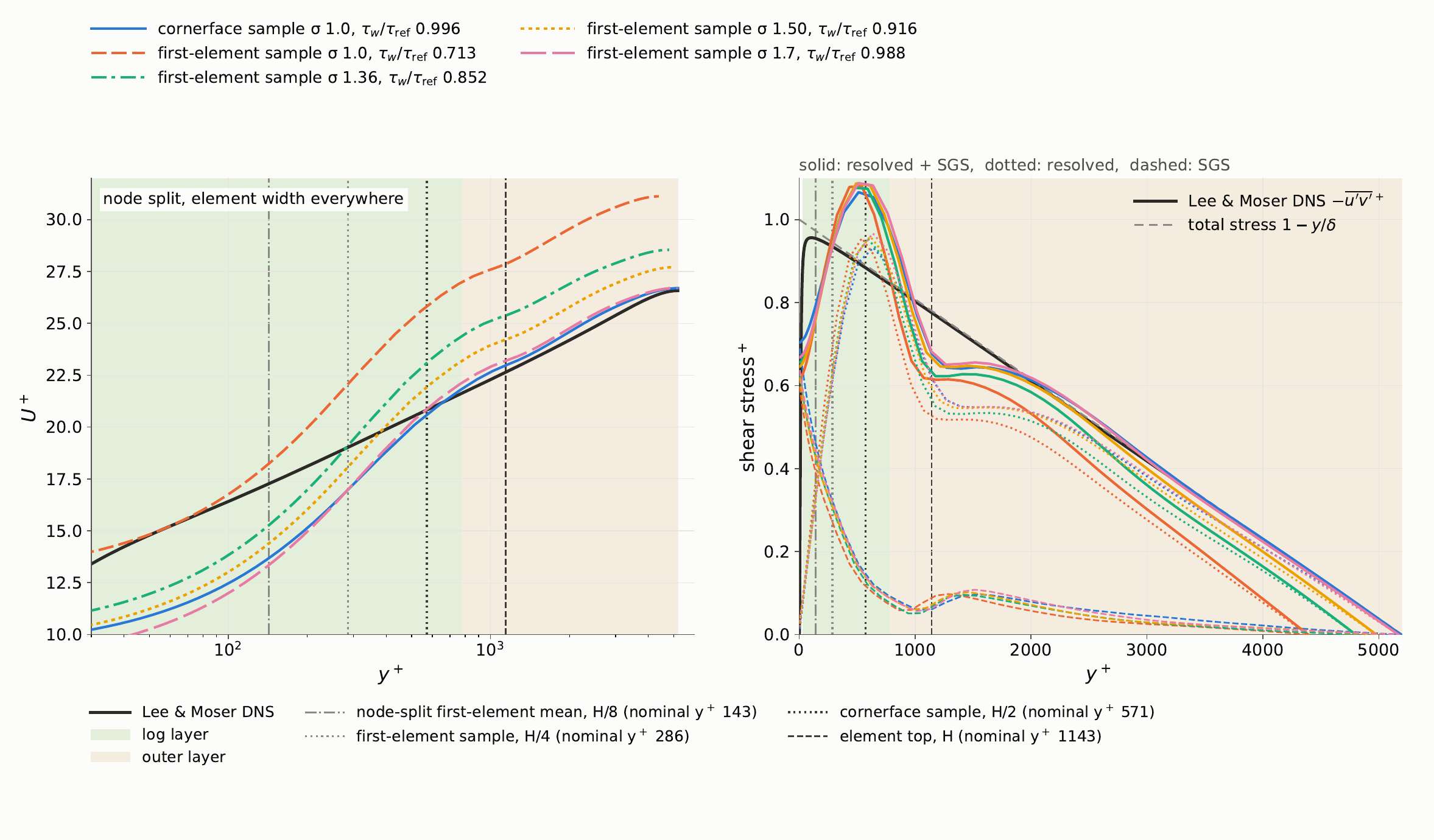}
\caption{Node-touching split with split-element sampling, compared to Wang style first layer element sampling with different $\sigma$ correction for channel flow at Re 5\,200}
\label{fig:fig1samplingcornerfacevsfirstelementnodesplit}
\end{figure}

\begin{figure}[htbp]
    \centering
    \begin{subfigure}[b]{0.48\textwidth}
        \centering
        \includegraphics[width=\textwidth]{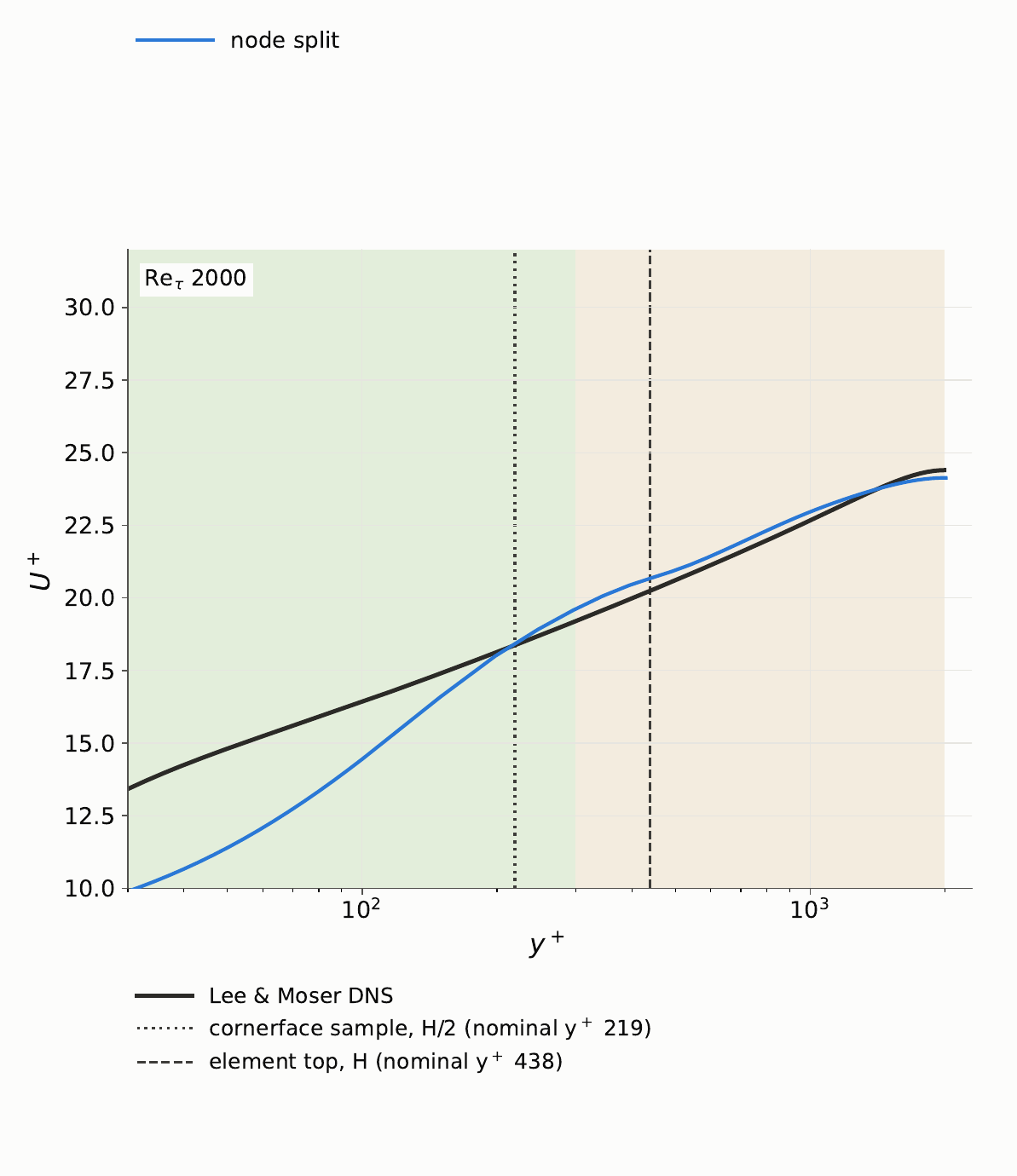}
        \caption{Evaluation at Reynolds number 2\,000}
        \label{fig:fig3anodesplitretau2000uplus}
    \end{subfigure}
    \hfill
    \begin{subfigure}[b]{0.48\textwidth}
        \centering
        \includegraphics[width=\textwidth]{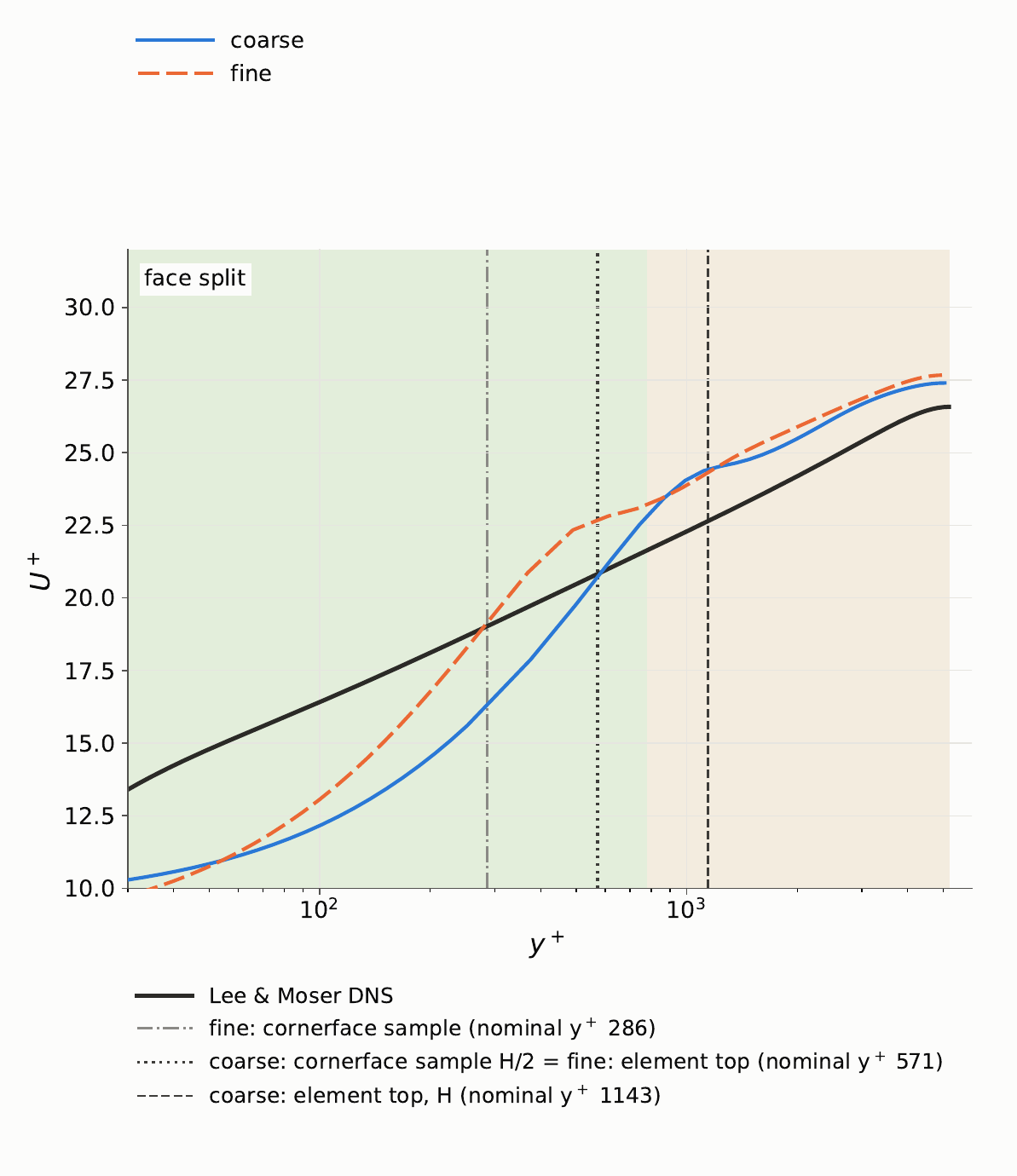}
        \caption{split-element sampling with face-touching split at Re 5\,200}
        \label{fig:fig2bfacesplitcoarsefineuplus}
    \end{subfigure}

    \caption{Verification of split-element sampling on a different Reynolds number and face-touching splitting}
    \label{fig:grid2x2}
\end{figure}

For our proposed  split-element sampling as illustrated in Figure~\ref{fig:fig0dcoarsenodesplitfront}, we did the same exercise about Vreman filter width, which can be found in Figure~\ref{fig:fig1samplingcornerfacevsfirstelementnodesplit}. Note that any element that has a node touching the wall was split for this test. We conclude that log layer mismatch is significantly mitigated compared to first layer element sampling.
One noticeable observation is that the previous calibrated $\sigma$ was not sufficient enough to shift the $U^+$ curve down as it did in the pristine coarse mesh. This is a further evidence of the sensitivity of Wang style calibration. At $\sigma = 1.50$, the predicted $\tau_{w}$ is 8.4\% short and it was 2.3\% short on the original mesh. At $\sigma=1.70$, $\tau_{w}/\tau_{ref}=0.988$, which apparently needs slightly more correction.
We also tested the approach at Reynolds number 2\,000 as shown in Figure~\ref{fig:fig3anodesplitretau2000uplus} and the conclusion remains the same.

When node-touching elements are all split into sub elements, the overhead would be non-negligible such that a face-touching splitting would be an option to reduce computational cost. We show the results in Figure~\ref{fig:fig2bfacesplitcoarsefineuplus}. The predicted $U^+$ results reveals a log layer mismatch which could be caused by the nonconforming interface between the sampled element face and the first layer unsplit elements as well as the decreased near wall resolution. However, at the sampling location the predicted value is correct. Hence, we do not chose to correct $\sigma$ as it is sufficient for wall model to work correctly at the sampling point. This mechanism is therefore different from Wang's $\sigma$ correction for log layer mismatch as his sampling point sits in the mismatched region. Noticeably,the calibrated $\sigma$ from previous discussions does not carry over to this mesh setup. Wang discussed that isotropic elements favor this type of calibration~\cite{wang2022high-wmles}. In contrast, the split-element sampling is not sensitive.

\clearpage
\subsection{Periodic hill flow}

\begin{figure}
\centering
\includegraphics[width=0.75\linewidth]{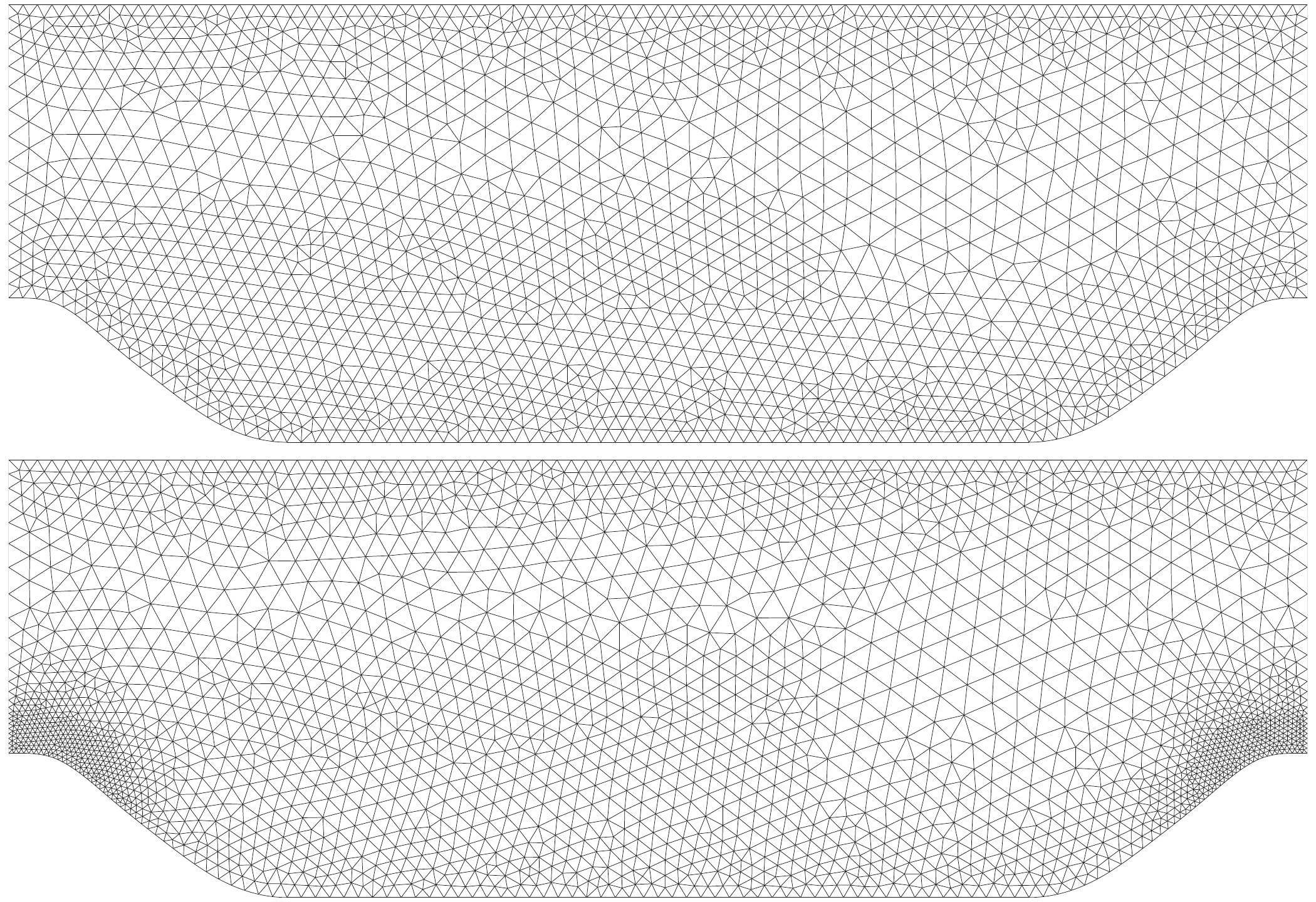}
\caption{Mesh for periodic hill flow. L0 (top), naive mesh based on $y^+$ estimation of the Reynolds number with nominal height of $0.1h$. L0R (bottom), crest refined to have a nominal height of $0.035h$ on top of L0.}
\label{fig:fig20hillmeshl0l0r}
\end{figure}

Equilibrium wall models often get criticized for not capable of predicting separation accurately.
In this  section, we use the periodic hill problem at Re 37\,000 to discuss the capability of the developed method.
The domain is $9h\times3.035h\times4.5h$, periodic in x and z. 
Two different meshes were generated as show in Figure~\ref{fig:fig20hillmeshl0l0r}. Two meshes had similar resolution with a nominal wall size $0.1h$, except that near crest, a round of hand-tuned refinement was done such that the nominal wall element size is $0.035h$. The coarse mesh before and after node-touching splitting had 214\,729 and 547\,873 elements and the fine mesh had 460\,352 and 1\,048\,835 elements  before and after.

\begin{figure}
\centering
\includegraphics[width=0.75\linewidth]{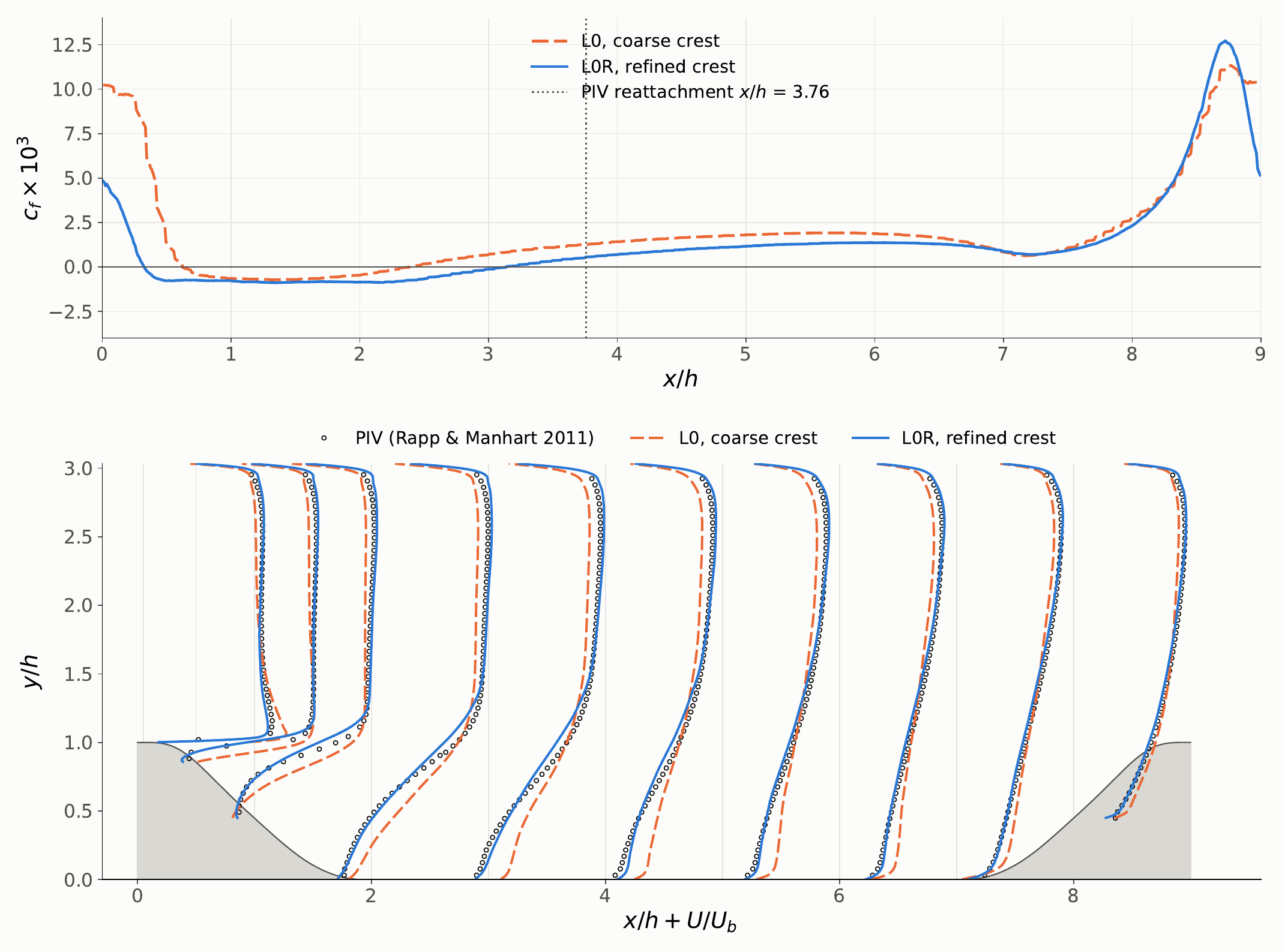}
\caption{Comparison of prediction of periodic hill flow on different meshes using element filter width. }
\label{fig:fig21hillcrestresolutioncfu}
\end{figure}

\begin{table}[h]
    \centering\small
    \caption{Periodic hill flow at $Re_h = 37\,000$. Predicted separation and reattachment location, bubble length $L_b$, and RMS error of $U/U_b$ and  $\overline{u'v'}/U_b^2$ against PIV averaged over the 10 stations}
    \begin{tabular}{llccccc}
      \toprule
      Mesh & Filter width, wall sample & sep. & reatt. & $L_b$ &   $U/U_b$ & $\overline{u'v'}/U_b^2$ \\
      \midrule
      L0  & element everywhere                                & 0.624 & 2.387 & 1.763 &  0.085 & 0.0037 \\
      L0  & subcell outer, element in wall-face elements      & 0.639 & 2.143 & 1.504 &  0.073 & 0.0044 \\
      \midrule
      L0R & element everywhere                                & 0.325 & 3.139 & 2.814 &  0.031 & 0.0056 \\
      L0R & subcell everywhere                                & 0.355 & 3.078 & 2.723 &  0.044 & \textbf{0.0025} \\
      L0R & subcell outer, element in wall-face elements      & 0.344 & 3.052 & 2.708 &  0.046 & 0.0032 \\
      \midrule
      L0R & element everywhere, first element $\sigma = 1.36$ & 0.207 & \textbf{3.404} & \textbf{3.197}  & 0.036 & 0.0041 \\
      L0R & element everywhere, first element $\sigma = 1.7$  & \textbf{0.168} & 3.313 & 3.145 &  \textbf{0.026} & 0.0046 \\
      \midrule
      \multicolumn{2}{l}{PIV (Rapp \& Manhart 2011~\cite{rapp2011flow})}                  &       & 3.76  &               &       &        \\
      \bottomrule
    \end{tabular}
    \label{tab:hill_filter_width}
  \end{table}

We show that the resolution near crest dictates prediction of the separation bubble size in Figure~\ref{fig:fig21hillcrestresolutioncfu}. When separation region was not correctly predicted, all the downstream statistics would be off from experimental data~\cite{RappManhart2011}.
In~\cite{lozano2022performance}, Lozano et al. reported allocating BL-conforming grids  more effectively along the growing boundary layer would suppress the streamwise accumulation of discretization and subgrid-scale errors. Our experiment was consistent with their findings.

\begin{figure}[htbp]
    \centering
    \begin{subfigure}[b]{0.48\textwidth}
        \centering
        \includegraphics[width=\linewidth]{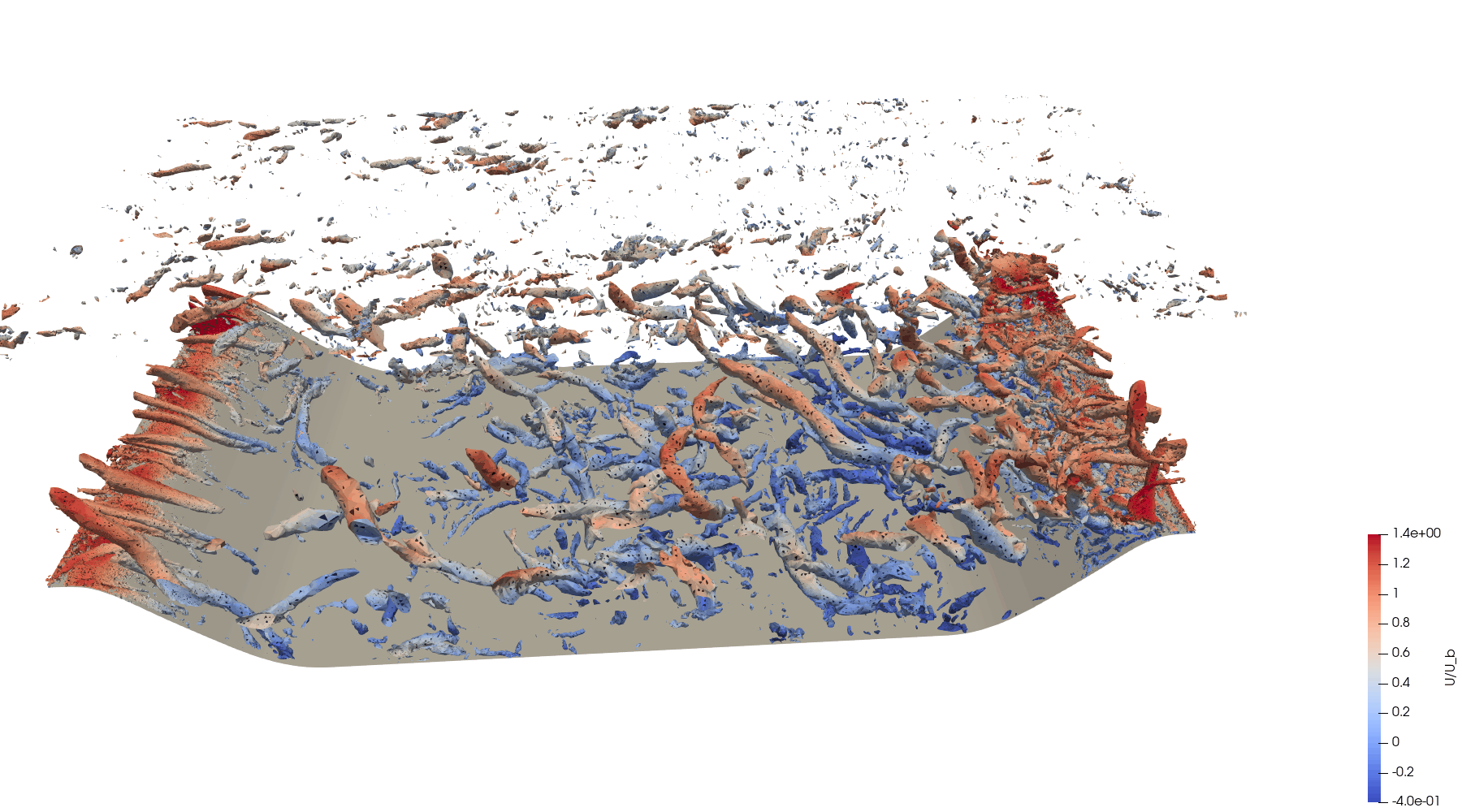}
        \caption{Element width everywhere}
        \label{fig:hill-q-element}
    \end{subfigure}
    \hfill
    \begin{subfigure}[b]{0.48\textwidth}
        \centering
        \includegraphics[width=\linewidth]{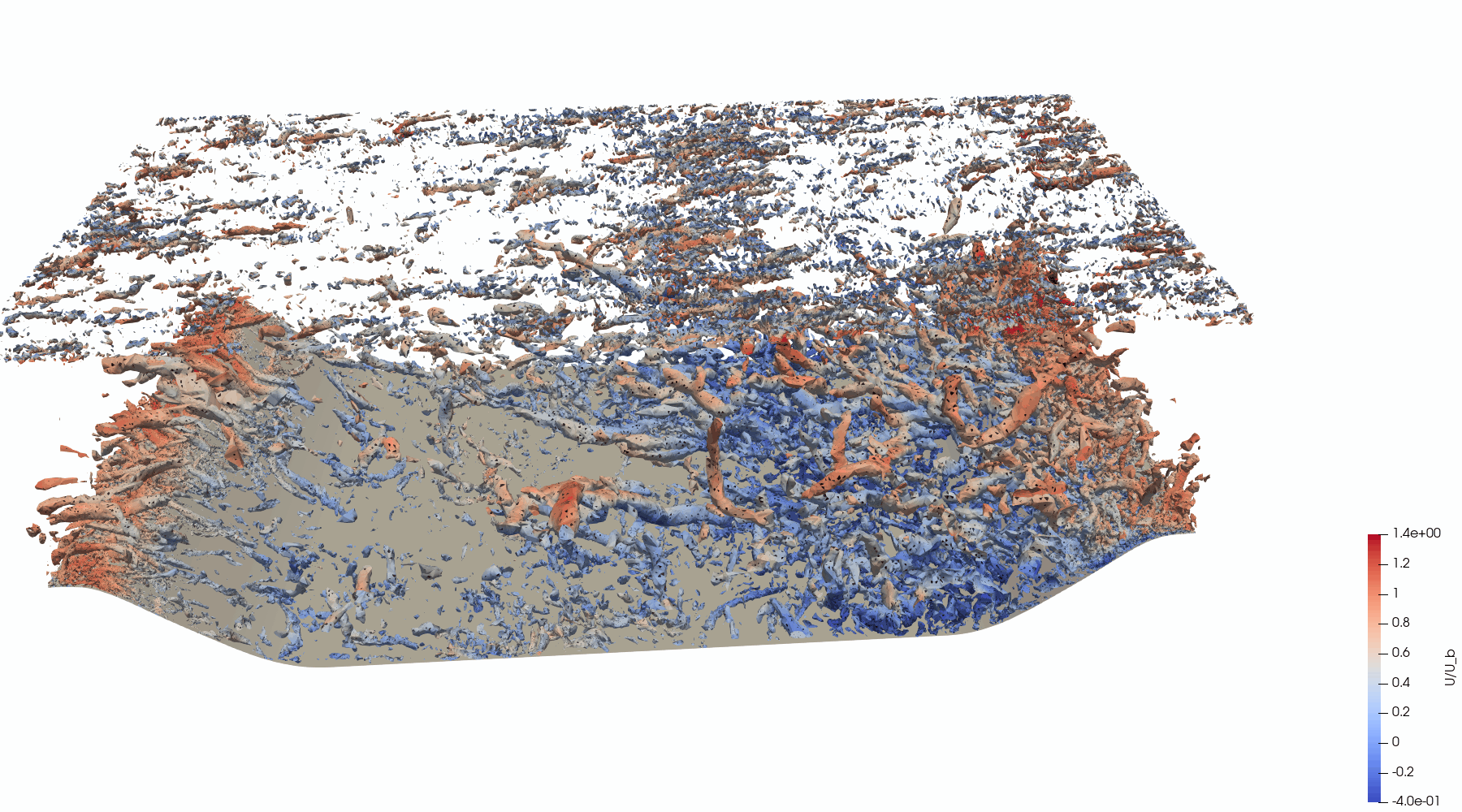}
        \caption{Subcell width everywhere}
        \label{fig:hill-q-subcell}
    \end{subfigure}
    \caption{Q criterion of the periodic hill using different filter width with split-element sampling}
    \label{fig:hill-q}
\end{figure}

\begin{figure}
\centering
\includegraphics[width=0.8\linewidth]{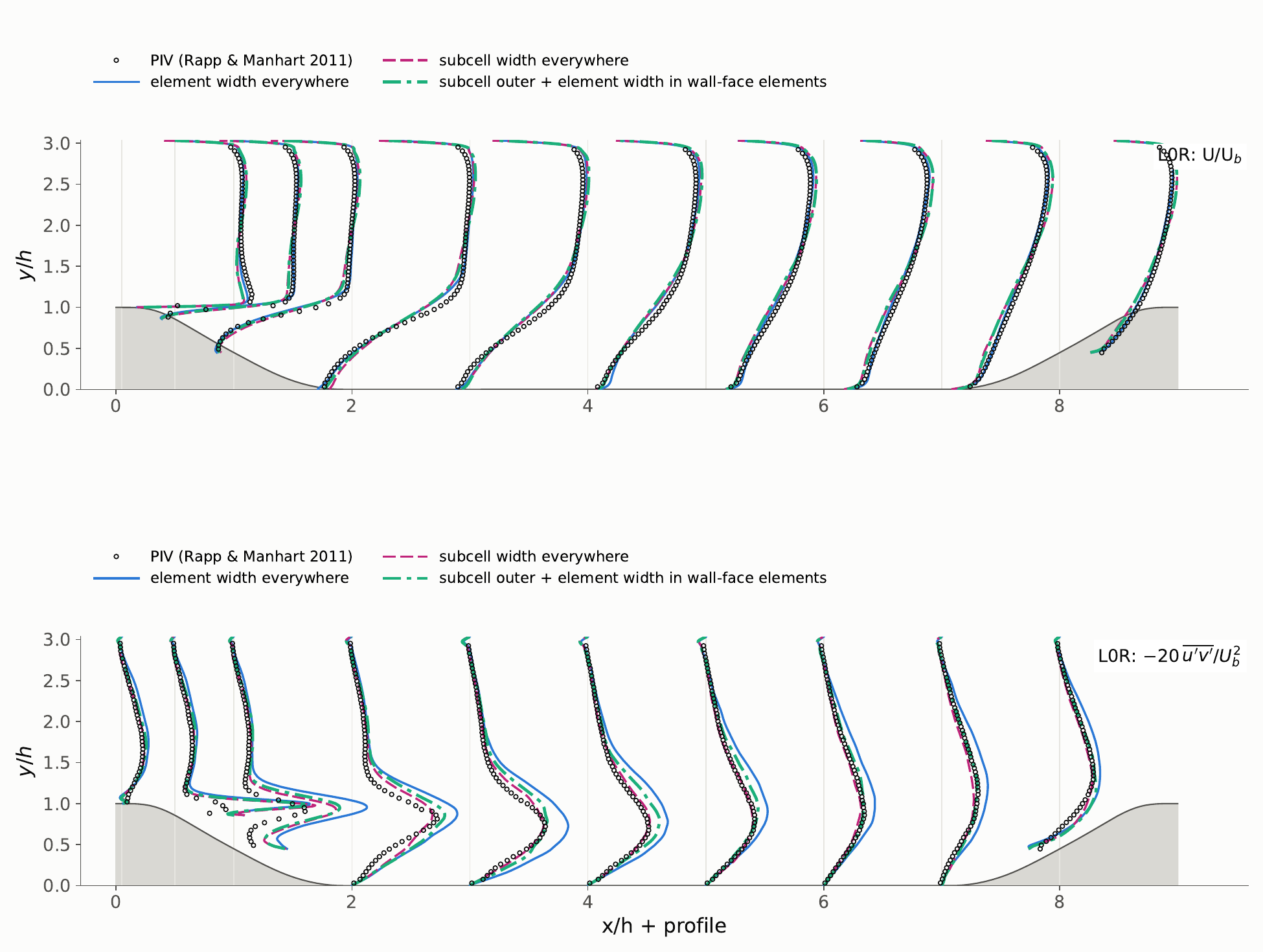}
\caption{Impact of filter width on the periodic hill flow at Re 37\,000}
\label{fig:fig25hillelementvssubcellprofiles}
\end{figure}

Also we tested the impact of Vreman filter, the results are tabulated in Table~\ref{tab:hill_filter_width} and plotted in Figure~\ref{fig:fig25hillelementvssubcellprofiles}.
It was a surprise that larger filter width, i.e. more SGS modeled viscosity, predicts earlier separation and later attachement. 
As we exam the solution closer, subcell filter width did better in downstream Reynolds stress. Prediction with subcell with followed PIV from $x/h$ from 2 to 8, while that with element width overshoot by 15–25\% everywhere there. In the meantime, element filter width was better at predicting mean $U$, about 1.3\% percentage better. 
In Figure~\ref{fig:hill-q}, we present the instantaneous Q-criterion colored by velocity in x direction.
Reducing the filter width to the sub-cell scale let the separated shear layer break down at the resolved scales, which corrected the downstream Reynolds-stress overshoot. 
However, in the upstream subcell and element filter performed equally bad in the shear sheet after separation as seen at station $x=0.5$. The mesh and polynomial resolution was inadequate to resolve the small scales in this region. 
Therefore, the choice of subcell or element filter width boils down to the compromise between SGS modelling and resolution.
Goc et al.~\cite{goc2021large} showed that outer-layer resolution and SGS dominates over wall models.
Lozano-Dur{\'a}n  and Bae  concluded that concluded that further improvements in WMLES should incorporate advances in subgrid-scale modelling to minimise error propagation to the wall model~\cite{lozano2023machine}.
The conducted comparison is consistent with their findings.
Moreover, it is informative for industrial applications where a marginally resolved resolution is more affordable.
 
\begin{figure}
\centering
\includegraphics[width=0.8\linewidth]{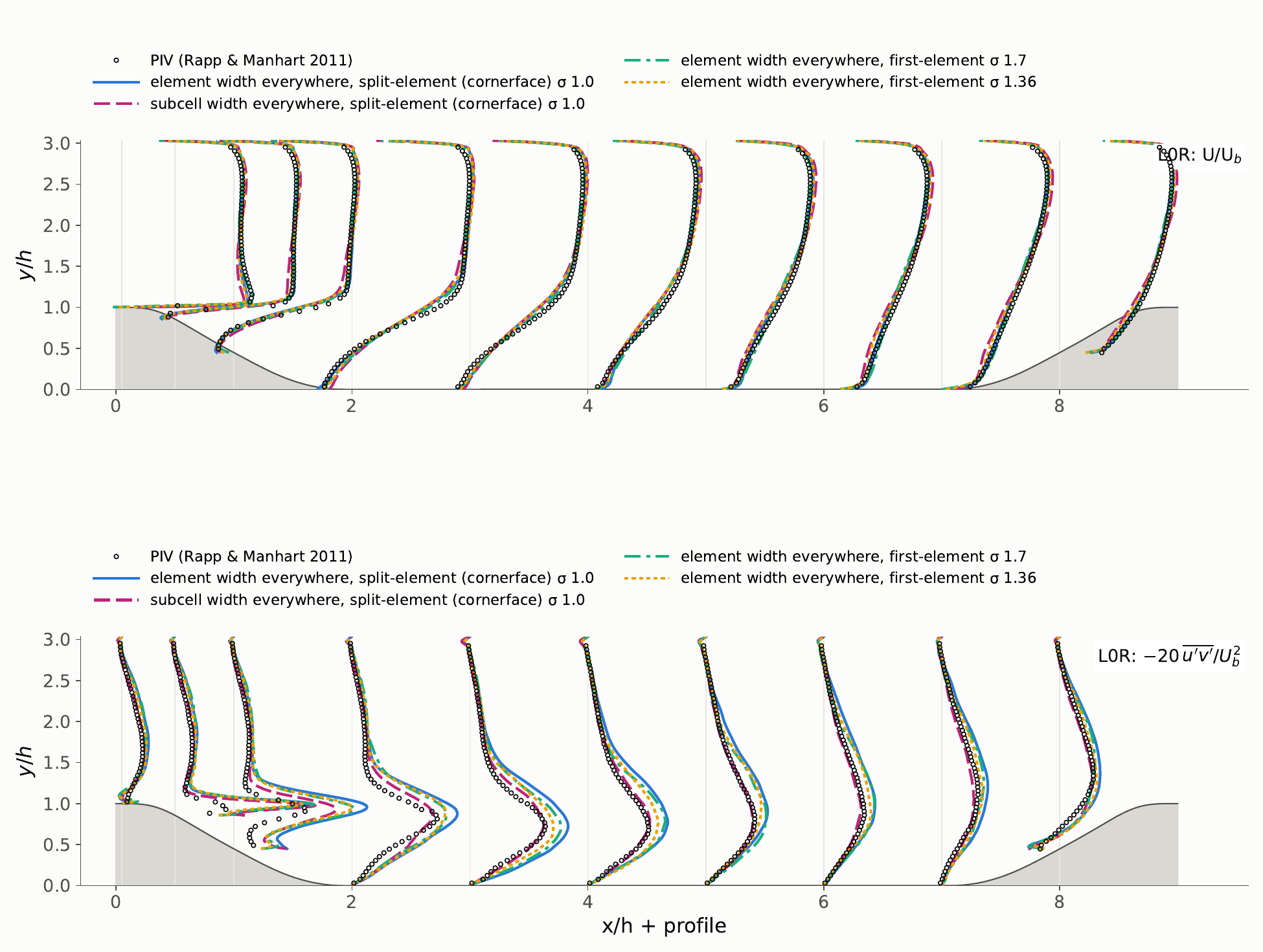}
\caption{Comparison of split-element sampling and first layer element sampling with different $\sigma$ corrections}
\label{fig:fig24hillwidthvsfirstelementprofiles}
\end{figure}

We further compared the split-element sampling approach with Wang style correction as plotted in Figure~\ref{fig:fig24hillwidthvsfirstelementprofiles}. Two different $\sigma$'s were tested and they actually predicted more separation. These values in channel flow on node-split mesh underpredicted the surface friction. But for periodic hill problem, they  moved the separation forward and reattachment downstream by a big margin. We could forecast a larger $\sigma>1.7$ calibrated in channel flow to $\tau_{w}/\tau_{ref}=1$ would further move the separation forward, as documented in Table~\ref{tab:hill_filter_width}. Noticeably, at the third station, there is a kink of the shear stress near wall for both $\sigma = 1.3$ and $\sigma = 1.7$, which is   a manifestation of the log layer mismatch of the first layer sampling.
Arguably, $\sigma =1.36$ gave better results instead of $\sigma = 1.7$. With that, Wang style calibration cannot be generalized to different flows and have a strong sensitively with SGS filter width and mesh resolution.
We could defensibly argue split-element sampling is better for its consistency.

\clearpage
\section{NASA CRM-HL at post-stall condition}\label{sec:crm-hl}
\begin{figure}
\centering
\includegraphics[width=0.75\linewidth]{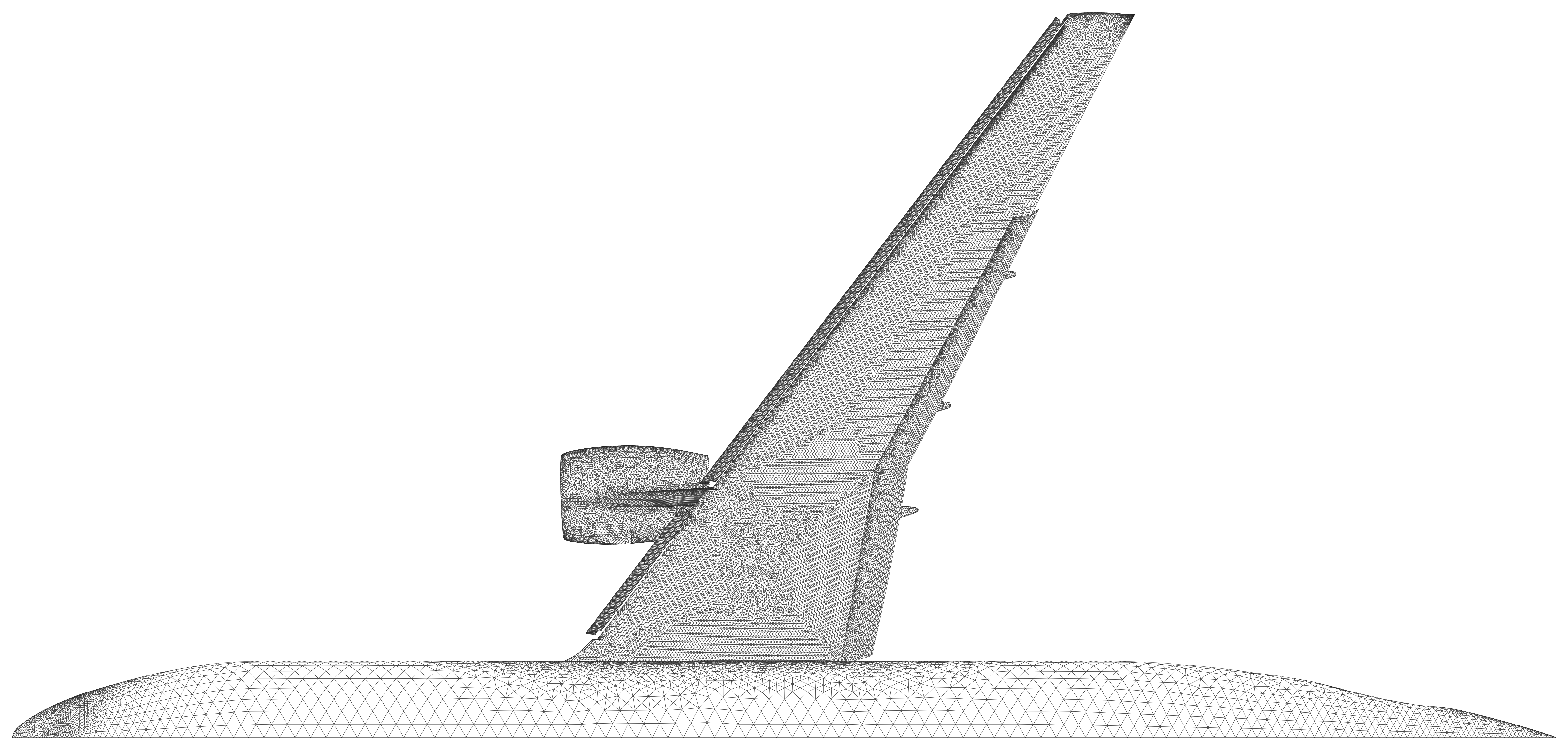}
\caption{Top view of the surface mesh of NASA CRM-HL model}
\label{fig:fig12crmhl2mmeshtop}
\end{figure}

We are concerned with the NASA CRM-HL model at post-stall condition with angle of attack $\alpha = 21.47^\circ$.
The mesh we conducted numerical studies with, shown in Figure~\ref{fig:fig12crmhl2mmeshtop}, is from the 4th high lift workshop (HLW4)~\cite{ruiz2022generation}. The mean aerodynamic chord (MAC) is 275.8 inches at full scale. It has 2,086,273 quadratic tetrahedra. It is an isotropic mesh where the height of first layer element varies a lot with a mean of 2.16 inch and min/max 0.023/41.8 inches.
We run all simulations at a normalized time step $2/275.8\approx7.3\times10^{-3}$ MAC/U.

\begin{figure}[htbp]
    \centering
    \begin{subfigure}[b]{0.48\textwidth}
        \centering
        \includegraphics[width=\textwidth]{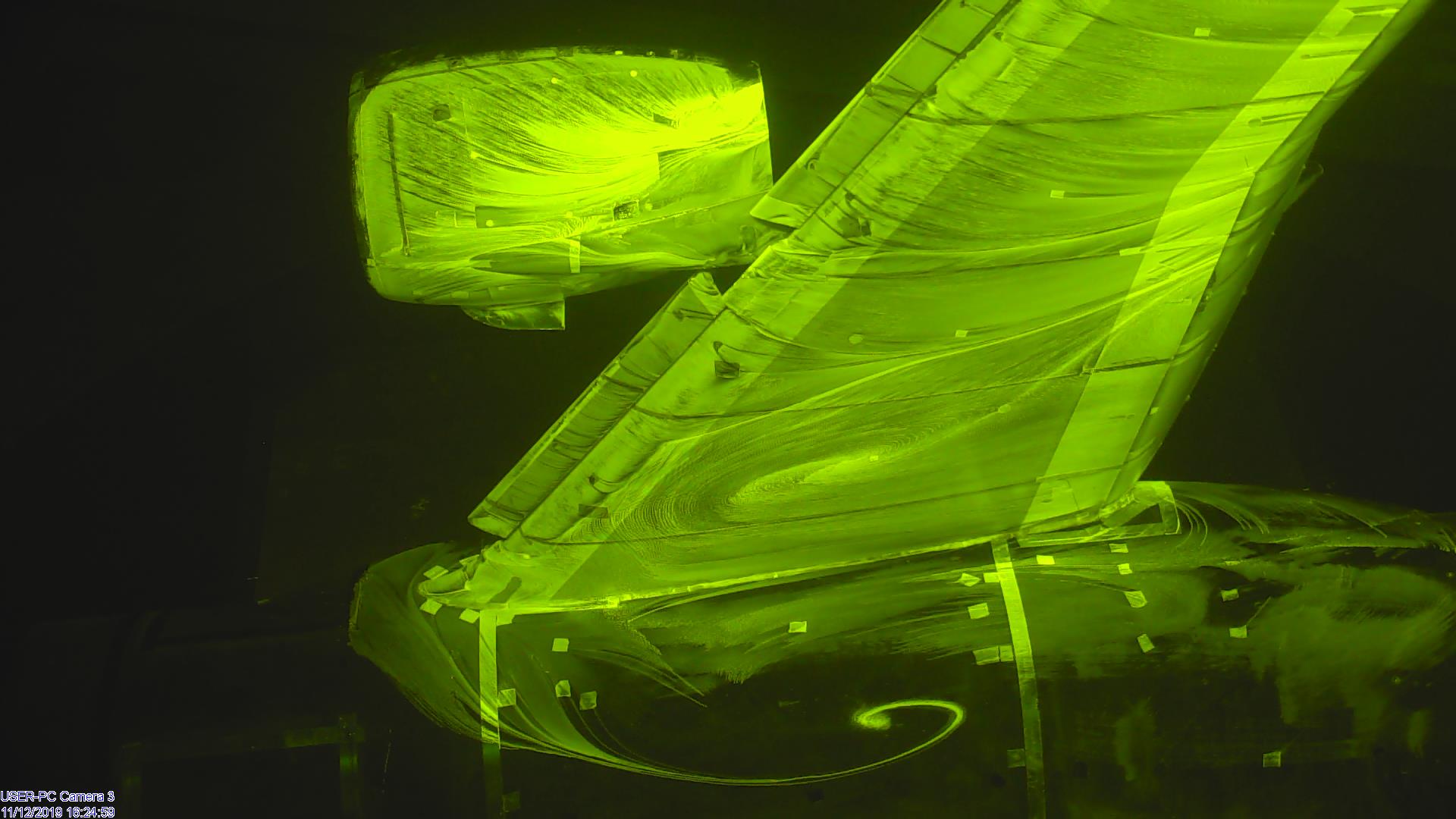}
        \caption{Inboard}
        \label{fig:exp-inboard}
    \end{subfigure}
    \hfill
    \begin{subfigure}[b]{0.48\textwidth}
        \centering
        \includegraphics[width=\textwidth]{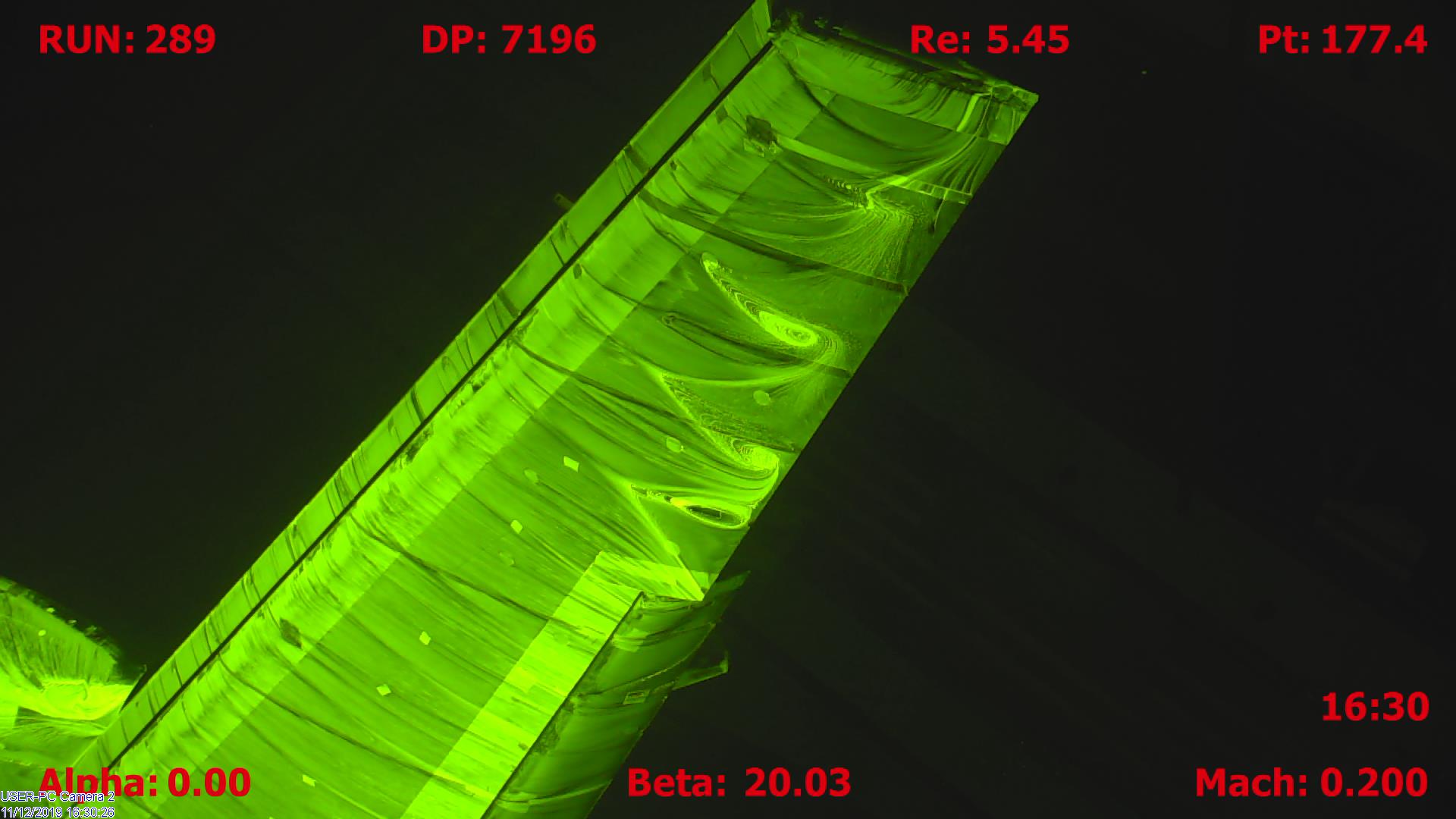}
        \caption{Outboard}
        \label{fig:exp-outboard}
    \end{subfigure}
    \caption{Oil flow from experiments~\cite{rumsey2023fourth}.}
    \label{fig:exp-oilflow}
\end{figure}

\subsection{The impact of Vreman SGS filter width on inboard separation}
\begin{figure}
\centering
\includegraphics[width=1\linewidth]{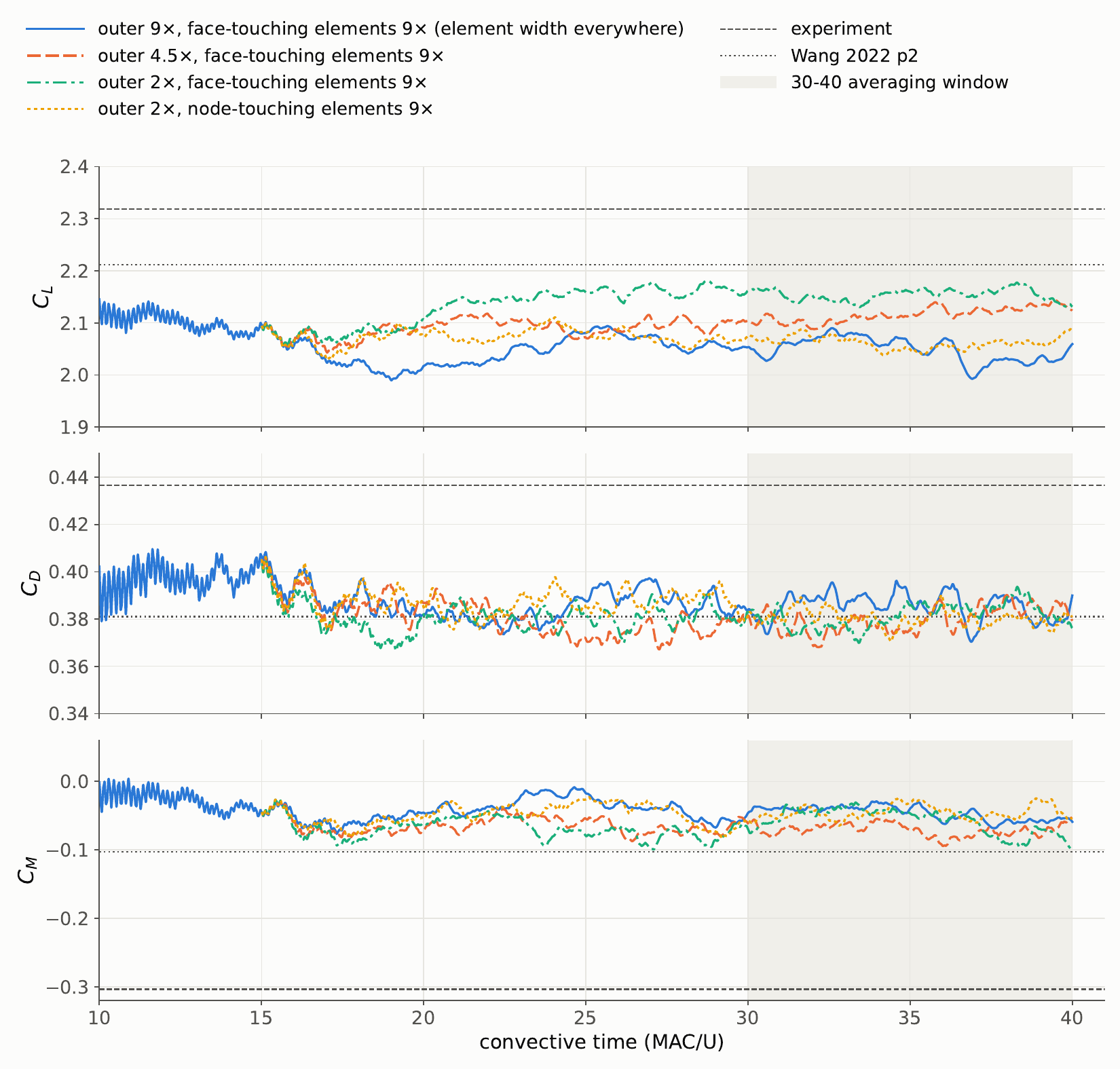}
\caption{Force history of different combinations of filter width for CRM-HL at post-stall condition using Wang style sampling. $9\times$ means $9\times$ the nominal SGS $\nu_t$ with subcell filter width.}
\label{fig:fig6crmhlsgsladderforces}
\end{figure}

\begin{figure}
\centering
\includegraphics[width=\linewidth]{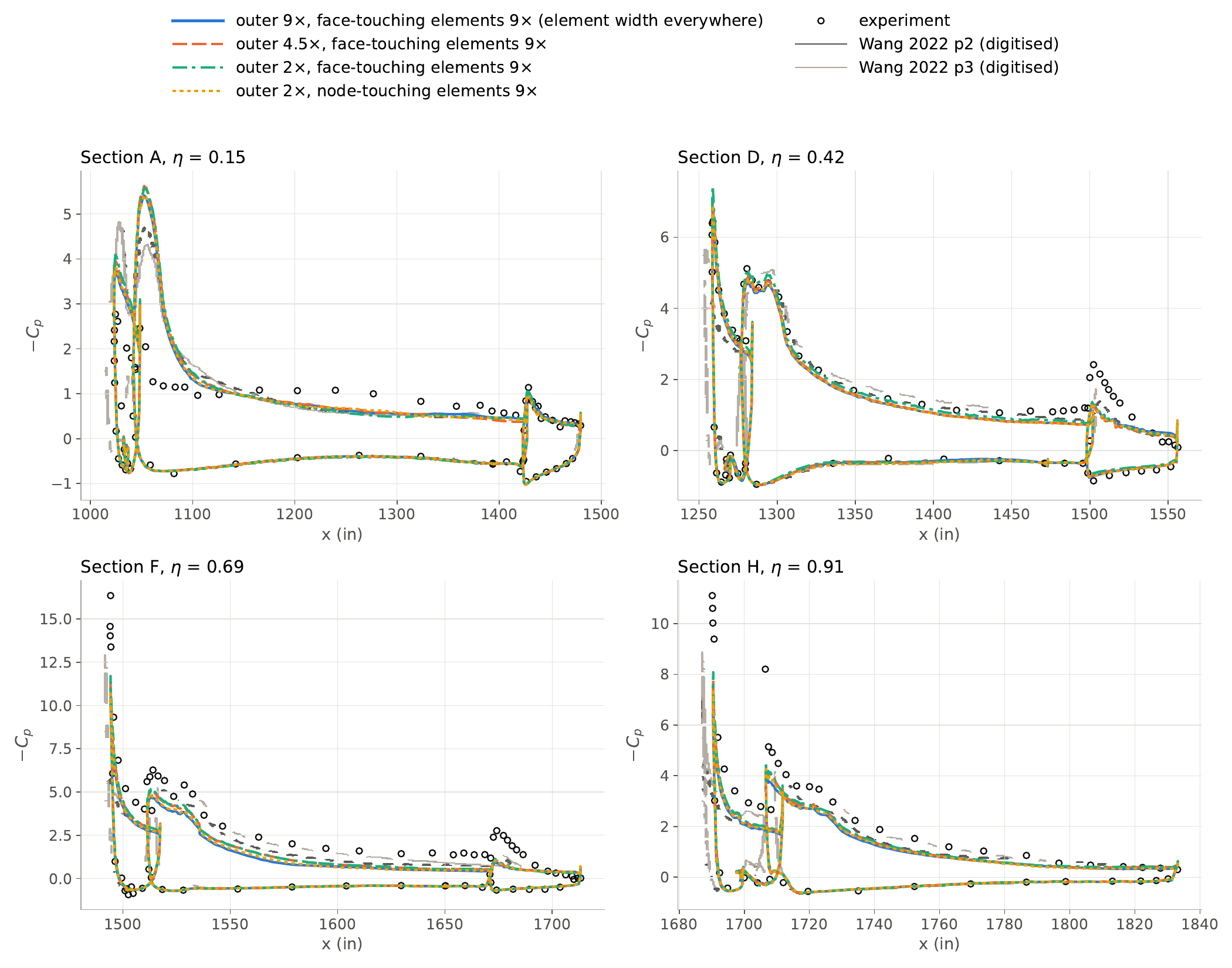}
\caption{Surface $C_p$ at different stations using Wang style first layer element sampling with different Vreman filter combinations for CRM-HL post stall simulations at $\alpha=21.47^\circ$. $9\times$ means $9\times$ the nominal SGS $\nu_t$ with subcell filter width.}
\label{fig:fig8crmhlcpsections}
\end{figure}

\begin{figure}[htbp]
    \centering
    \begin{subfigure}[b]{0.48\textwidth}
        \centering
        \includegraphics[width=\textwidth]{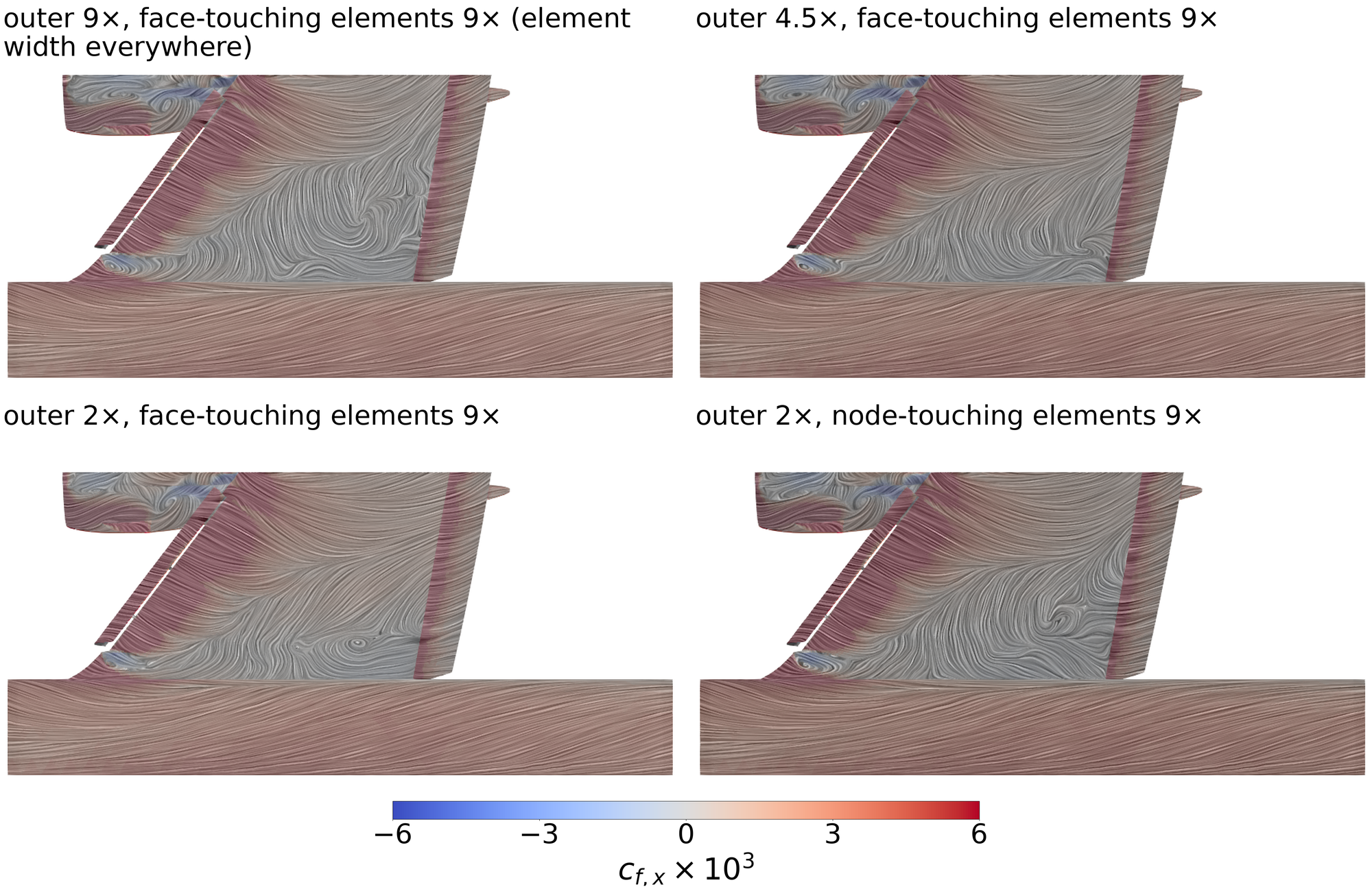}
        \caption{Inboard}
        \label{fig:crml-zj-inboard}
    \end{subfigure}
    \hfill
    \begin{subfigure}[b]{0.48\textwidth}
        \centering
        \includegraphics[width=0.5\textwidth]{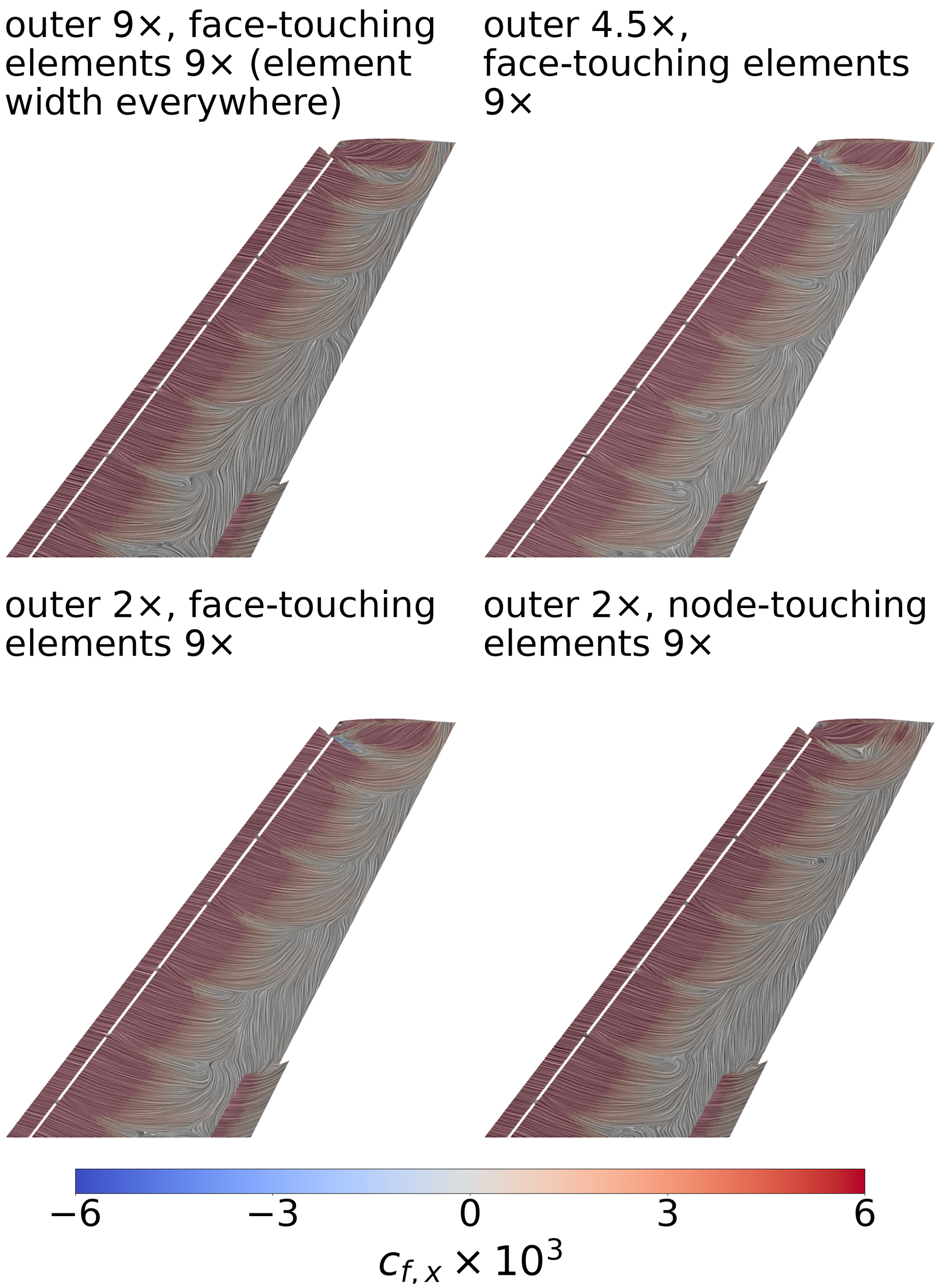}
        \caption{Outboard}
        \label{fig:crm-zj-outboard}
    \end{subfigure}
    \caption{Surface friction oil flow of the Vreman filter width sweep using first element sampling. $9\times$ means $9\times$ the nominal SGS $\nu_t$ with subcell filter width.}
    \label{fig:zj-style-oilflow}
\end{figure}

In HLW4, it was found that most of the WMLES struggled with inboard separation prediction~\cite{rumsey2023fourth}. And the reported wind tunnel results indicated that inboard separation was very sensitive to wind tunnel floor, which might be where the disagreement of free-air simulation originated from.
Our first attempt with Wang style first layer element sampling was using  element-filter width for face-touching elements and subcell width for outer elements and we were not able to predict 
the inboard separation at all. 
In this section, we use Wang style first layer element sampling approach to discuss the impact of Vreman SGS filter width. A sweep of different combinations of filter width for outer elements was done while the wall-face elements used element width in all simulations. $\sigma = 1.36$ was used to match the value used in Wang's work~\cite{wang2022high-wmles}.
Specifically, we tried 4 different combinations: (a) element filter width everywhere (first row of data in~Table~\ref{tab:crmhl_unsplit}); (b) element filter width for face-touching elements and $\sqrt{4.5}\times$ subcell width elsewhere (second row of data in~Table~\ref{tab:crmhl_unsplit}); (c) element filter width for face-touching elements and  $\sqrt{2}\times$ subcell width elsewhere (third row of data in~Table~\ref{tab:crmhl_unsplit}); (d) element filter width for node-touching elements and  $\sqrt{2}\times$ subcell width elsewhere (fourth row of data in~Table~\ref{tab:crmhl_unsplit}).
We used element filter width everywhere to run the simulation to 15 MAC/U to generate a seed state and all other runs restarted from the seed.
The predicted force histories are shown in Figure~\ref{fig:fig6crmhlsgsladderforces} and the surface $C_p$ are show in Figure~\ref{fig:fig8crmhlcpsections}.
All variations under-predicted forces compared to Wang's results~\cite{wang2022high-wmles} as shown in Table~\ref{tab:crmhl_unsplit}. 
This is plausible as our implementation of SGS is different and Wang's work~\cite{wang2022high-wmles} possibly used their calibrated values in later published work~\cite{duan2024calibrating}.
But roughly, our predicted results are close. If judged by $C_M$, $\sqrt{4.5}\times$ outer subcell filter width is the closest and if judged by $C_L$, $\sqrt{2}\times$ outer subcell filter width is closer. The overall observation is that larger outer filter width led to larger inboard separation as shown in the inboard oid flow in Figure~\ref{fig:crml-zj-inboard}. Less filter led to better outboard predictions as shown in Figure~\ref{fig:fig8crmhlcpsections}. One special case is using element filter width for all node touching elements, the $C_L$ and $C_M$ prediction were the worst. Compared to the oil flow from experiments in Figure~\ref{fig:exp-oilflow}, larger filter width yielded better inboard separation; with current resolution, they all over predicted the separation in outboard region while major ``pizza'' pattern were observed with more separation. 

To conclude the outer layer SGS modeling dictates the inboard separation predictions. More SGS modeling tends to lead to more separation at the cost of less accurate predictions at less-separated regions. To find the best filter width of SGS modeling remains an open question and our experiments done here does not suggest the calibration work Duan and Wang conducted~\cite{duan2024calibrating} can generalize to separated flows.

\begin{table}[t]
    \centering
    \small
    \setlength{\tabcolsep}{4pt}
    \caption{First-element sampling predictions of CRM-HL, $\alpha = 21.47^\circ$, using different SGS $\nu_t$. $\nu_t$ in units of the subcell-width value; the wall band is face-touching or node-touching elements.}
    \label{tab:crmhl_unsplit}
    \begin{tabular}{lcccc}
      \toprule
      Outer $\nu_t$ & Band & $C_L$ & $C_D$ & $C_M$ \\
      \midrule
      $9\times$   & face & 2.048 & 0.385 & $-0.046$ \\
      $4.5\times$ & face & 2.116 & 0.380 & $-0.071$ \\
      $2\times$   & face & 2.154 & 0.382 & $-0.058$ \\
      $2\times$   & node & 2.062 & 0.380 & $-0.045$ \\
      \midrule
      \multicolumn{2}{l}{Wang (2022), $p=2$~\cite{wang2022high-wmles}} & 2.212 & 0.381 & $-0.103$ \\
      \multicolumn{2}{l}{Wang (2022), $p=3$~\cite{wang2022high-wmles}} & 2.375 & 0.390 & $-0.201$ \\
      \multicolumn{2}{l}{Experiment~\cite{rumsey2023fourth}}         & 2.318 & 0.437 & $-0.304$ \\
      \bottomrule
    \end{tabular}
  \end{table}

\clearpage

\subsection{Split-element sampling simulations}

\begin{figure}
\centering
\includegraphics[width=0.7\linewidth]{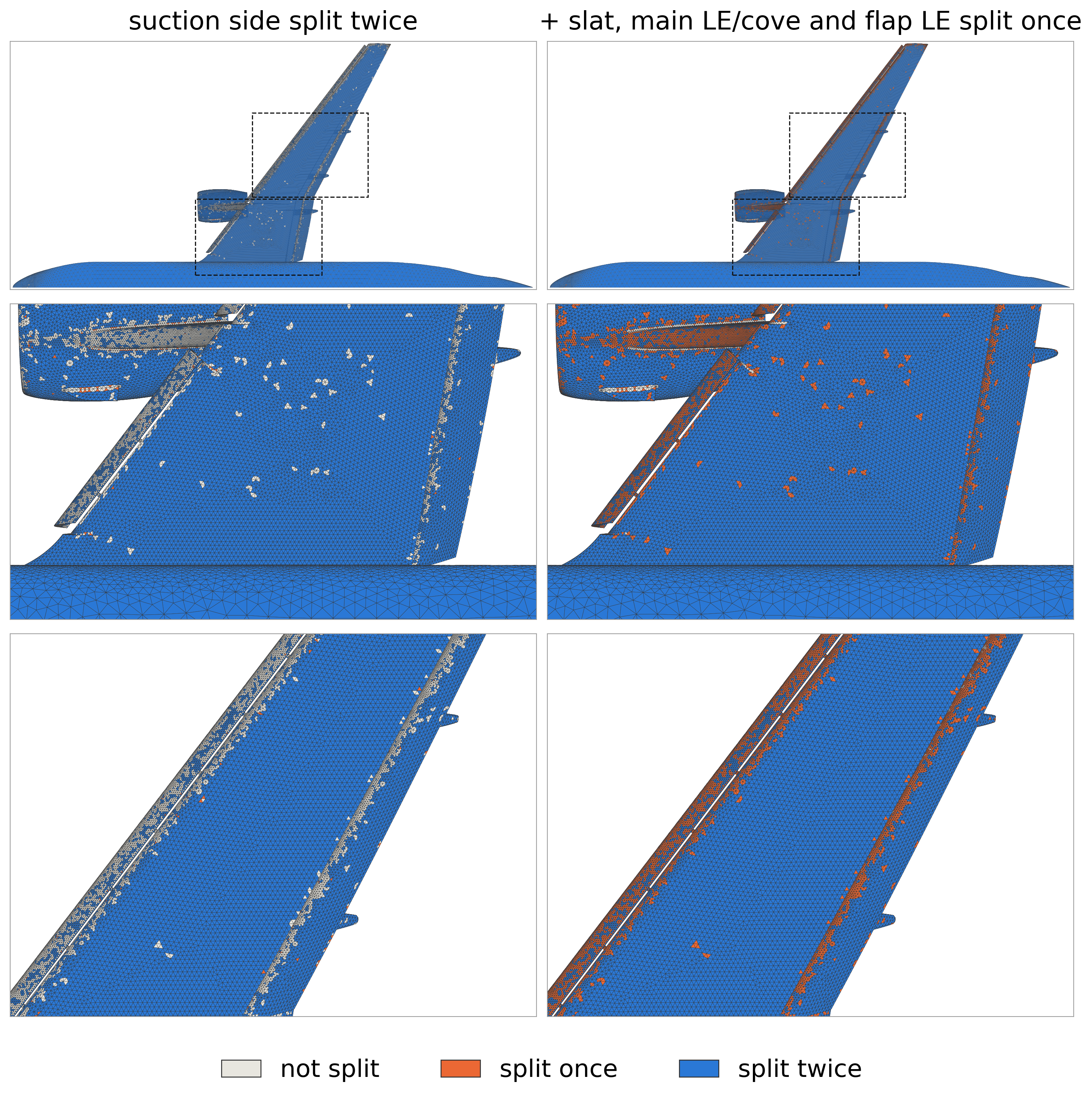}
\caption{Illustration of element splitting at different locations.}
\label{fig:fig13crmhlsplitlevels}
\end{figure}

 In this section, we test the split-element sampling for post stall simulations. We had two variations of splitting of the suction side of elements.
The first one split all elements on the suction side twice for wall elements that has a height larger than 2.164 inch (mean of first layer elements), which had 5\,193\,622 resultant elements to match the sampling height of first layer element sampling height.
Splitting twice means consecutively split any element which has a face on the wall in the selected region and if a child element after the first split has no wall face, it will not be split. 
 And this split covered the majority surface area of the main wing body.
The second one further split elements that have a height between 0.5 inch and 2.164 inch once which covered most of the leading edge elements, resulting in 5\,874\,925 elements.
We did not split elements that has an aspect ration larger than 20 which are mainly in the trailing edge and shorter elements due to the fact of penalty on the convergence speed of the implicit solver.
 Pressure side were not split. Note that the suction side and pressure side were defined a the parallel plane of the top view instead of with respect to inflow direction.
 The split pattern can be found in Figure~\ref{fig:fig13crmhlsplitlevels}.
Split-element sampling was used for elements that has corresponding corner face and first layer element sampling were used for elements which were not split.
 No sigma correction was used anywhere in split-mesh runs, i.e., $\sigma = 1.0$.
Simulation were restarted from from the same seed used in the previous discussions. 
Two simulations were run till 65 MAC/U when we clearly observed the flow settled down. Average was taken from 50-65 MAC/U.

\begin{figure}
\centering
\includegraphics[width=0.7\linewidth]{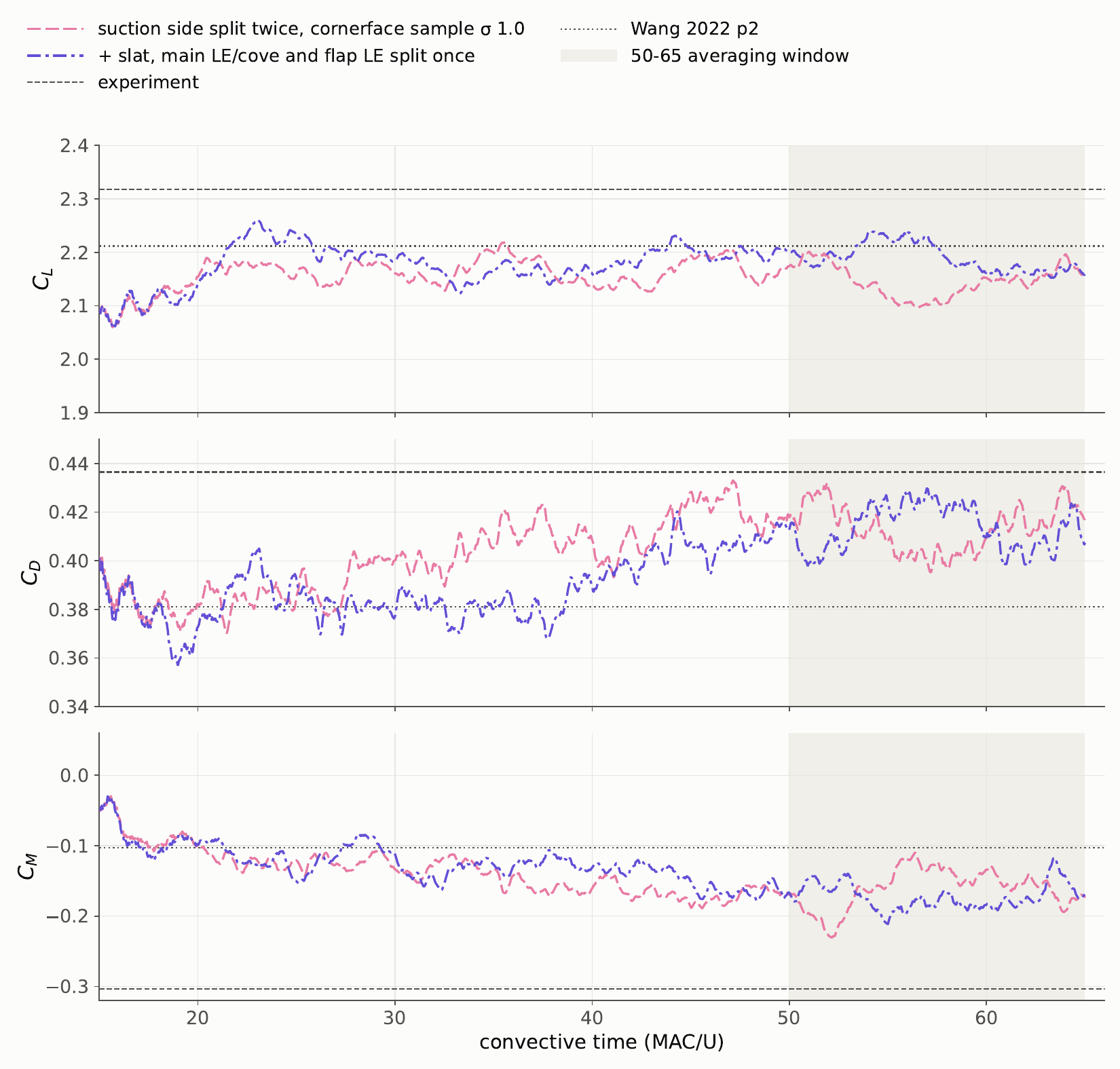}
\caption{Force histories of CRM-HL post stall $\alpha = 21.47^\circ$ simulations with different mesh split using element width filter.}
\label{fig:fig9crmhlsplitforces}
\end{figure}

\begin{figure}
\centering
\includegraphics[width=\linewidth]{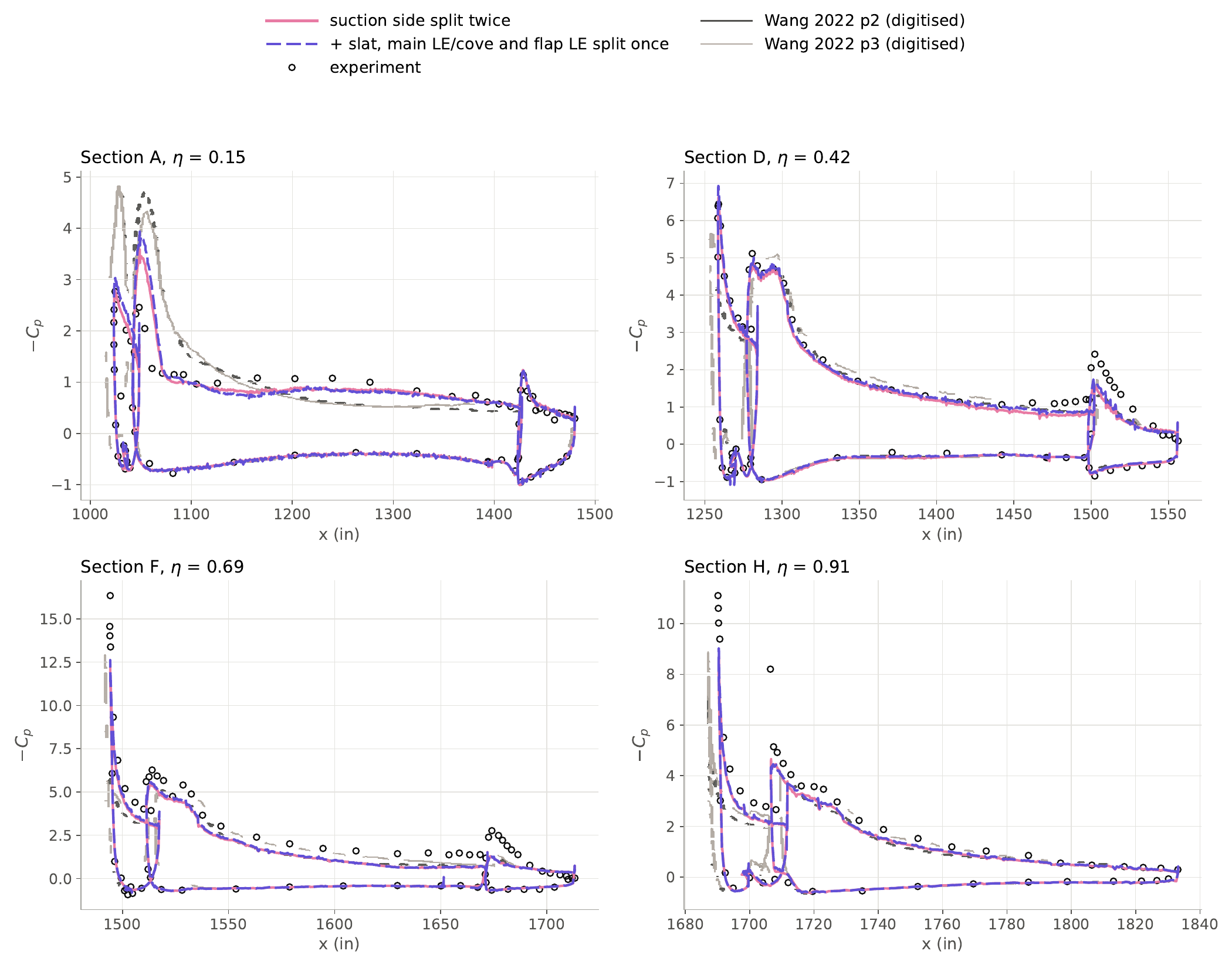}
\caption{Surface $C_p$ at different stations on the split-element runs using split-element sampling}
\label{fig:fig11crmhlsplitcpsections}
\end{figure}

In Table~\ref{tab:crmhl_split}, we document the predicted force statistics. And the loading histories can be found in Figure~\ref{fig:fig9crmhlsplitforces}. We under-predicted 5.5\% $C_l$, 5.2\% $C_d$ and 43.4\% $C_M$ with the finest mesh. The post stall condition is a challenging problem while most of the WMLES simulations in HLW4 struggled to predict the inboard separation. From our $C_p$ data at different stations in Figure~\ref{fig:fig11crmhlsplitcpsections}, at inboard station $\eta=0.15$, the $C_p $ curve reflected the capture of the inboard separation very well. 
It was pointed to the wind tunnel floor that had a significant impact on the inboard separation. 
Our experiments suggested that it is WMLES itself being very sensitive to the outer layer, when the outer layer is marginally resolved. In this case, the Vreman filter in outer layer dictated the prediction.
We were not able to predict inboard separation on the first plit mesh with subcell filter width either. 
The run was terminated at around 25 MAC/U when we discovered no signs of inboard separation and shifted our focus to experimenting with SGS filter width as reported in previous discussions.

\begin{figure}
\centering
\includegraphics[width=0.7\linewidth]{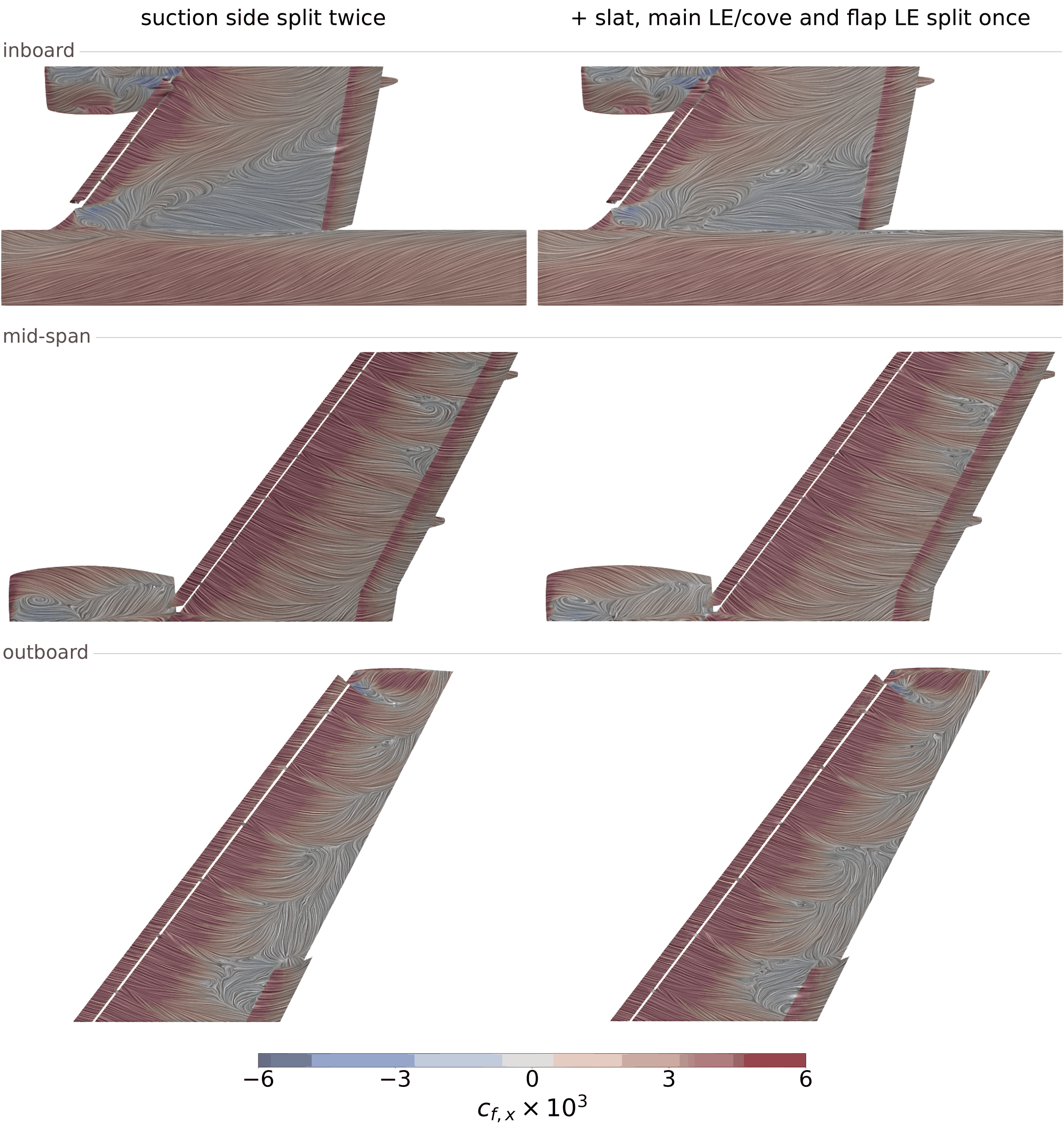}
\caption{Surface friction oil flow of two split-element sampling simulations. Top, inboard flow. Middle, mid-span flow. Bottom, outboard flow.}
\label{fig:fig10crmhlsplitoilstacked}
\end{figure}

In Figure~\ref{fig:fig10crmhlsplitoilstacked}, the inboard surface friction oil flow of two simulations are shown where a clear inboard separation can be observed spanning all the way from trailing edge wing-fuselage to the leading edge.
Regarding the lose of predicted force values, the middle section showed more separation compared to experiments. And the current resolution did a poor job at the flap, which is also evident in the surface $C_p$ figure.
Compared to experimental data~\ref{fig:exp-oilflow}, both runs captured the inboard separation and outboard "pizza" pattern. However, numerical simulations over-predicted a separated region near the end of the flap.
But overall, with 50-60M degree of freedoms per equation, being able to capture the major physics for this challenging problem is a strong evidence of the reliability of the developed DG-FR WMLES framework.

 \begin{table}[t]
    \centering
    \small
    \setlength{\tabcolsep}{4pt}
    \caption{Split-element sampling predictions of CRM-HL, $\alpha = 21.47^\circ$. SGS using element filter width.}
    \label{tab:crmhl_split}
    \begin{tabular}{lccc}
      \toprule
      Case & $C_L$ & $C_D$ & $C_M$ \\
      \midrule
       no split, first-element sampling  & 2.048 & 0.385 & $-0.046$ \\
      suction side split twice & 2.146 & 0.413 & $-0.161$ \\
      +main-element leading edge/cove and flap leading edge split once & 2.190 & 0.414 & $-0.172$ \\
      \midrule
      {Wang (2022), $p=2$~\cite{wang2022high-wmles}} & 2.212 & 0.381 & $-0.103$ \\
      {Wang (2022), $p=3$~\cite{wang2022high-wmles}} & 2.375 & 0.390 & $-0.201$ \\
      Experiment~\cite{rumsey2023fourth}         & 2.318 & 0.437 & $-0.304$ \\
      \bottomrule
    \end{tabular}
  \end{table}

\clearpage
\section{Conclusions}\label{sec:conclusion}
We propose a split-element sampling approach for WMLES with FR-DG on unstructured tetrahedral elements for industrial applications. 
The proposed method can mitigate the log layer mismatch without any parameter tuning while the compactness is favored for multi-GPU computing.
We use an industrial application, i.e., CRM-HL model at post stall condition, to demonstrate WMLES with proper SGS modeling can predict largely separated flows with coarse grids.
Our empirical recommendation is using an element filter width which is also backed by the periodic hill flow studies.
Elements are split through morton encoding for tetrahedron~\cite{burstedde2016tetrahedral} in the split-element sampling approach. Currently, we can only make it work at initial mesh setup.
A prospective direction is to port it to GPU to enable dynamic mesh adaptation such that improving outer layer resolution in shear layers could be achieved instead of SGS tuning.
The author is neutral about whether SGS tuning or increasing resolution should be the solution as they are essentially a compromise to make between modeling and resolution. However, proper SGS modeling is attractive for CFD practitioner who does not have access to massive computing hardware. The longest simulation done in this work was within 30 hours using a 10 year-old hardware.

\section*{Acknowledgment}
The author is grateful to ZJ Wang for his guidance on WMLES with FR-DG methods.
 \section*{Funding}
The author declares that no funds, grants, or other support were received during the preparation of this manuscript.
\section*{Competing Interests }
The author declares that he has no known competing financial interests or personal relationships that could have appeared to influence the work reported in this paper.
\clearpage

\printcredits

\bibliographystyle{cas-model2-names}

\bibliography{split-element-sampling-for-DG-FR-WMLES}


\end{document}